\documentclass[onecolumn,authoryear]{els-mrw} 

\usepackage{amsmath,amssymb,amsfonts,amsthm,makeidx,graphicx,bm}
\usepackage{txfonts}
\usepackage{helvet}
\usepackage{braket}
\usepackage{comment}

\usepackage[normalem]{ulem}

\newcommand{\beq}{\begin{eqnarray}}
\newcommand{\eeq}{\end{eqnarray}}
\def\x{{\boldsymbol x}}
\def\y{{\boldsymbol y}}
\def\r{{\boldsymbol r}}
\def\k{{\boldsymbol k}}
\def\v{{\boldsymbol v}}
\def\p{{\boldsymbol p}}
\def\q{{\boldsymbol q}}
\def\X{{\boldsymbol X}}
\def\bra#1{\langle#1\vert}
\def\ket#1{\vert#1\rangle}
\newcommand{\nn}{\nonumber\\ }
\newcommand{\del}{\partial}
\def\rmd{{\rm d}}
\def\rme{{\rm e}}

\begin{document}
\fontsize{12pt}{16pt}\selectfont

\chapter{Quarkonium in the Quark-Gluon Plasma}\label{chap1}

\author[1]{Yukinao Akamatsu}%
\author[2]{Jean-Paul Blaizot}%
\author[3]{Miguel \'{A}ngel Escobedo}%

\address[1]{\orgname{National Institute of Technology, Matsue College}, \orgdiv{Department of Science and Humanities}, \orgaddress{Matsue 690-8518, Japan}}
\address[2]{\orgname{Universit\'e Paris Saclay, CNRS, CEA}, \orgdiv{Institut de physique th\'eorique}, \orgaddress{91191 Gif-sur-Yvette, France}}
\address[3]{\orgname{Universitat de Barcelona}, \orgdiv{Departament de F\'isica Qu\`antica i Astrof\'isica and Institut de Ci\`encies del Cosmos}, 
\orgaddress{Mart\'i i Franqu\`es 1, Barcelona, 08028, Catalonia, Spain}}

\articletag{Chapter Article tagline: update of previous edition,, reprint..}

\maketitle

\small{
{\bf{\textsf{Key Points}}}
\begin{itemize}
\item Quarkonium suppression in heavy-ion collisions has been a key probe of color screening in the quark-gluon plasma.
\item The imaginary part of the quarkonium potential in the quark-gluon plasma suggests an open quantum system description of quarkonium.
\item The open quantum system framework has been widely employed to describe the real-time dynamics of quarkonium in the quark-gluon plasma.
\end{itemize}
}

\begin{abstract}[Abstract]
Quarkonium production and suppression in heavy-ion collisions provide important probes of the quark-gluon plasma (QGP). Understanding the in-medium evolution of quarkonium requires a description of its nonequilibrium quantum dynamics, where quantum coherence, color transitions, and dissipative interactions with the surrounding medium play essential roles. In recent years, the open quantum system framework has become an increasingly important tool for understanding quarkonium dynamics and interpreting experimental observables. In this review, we discuss quarkonium in the QGP from the perspective of open quantum systems, with particular emphasis on the quantum master equation approach.

We first introduce the open quantum system framework and its application to heavy quark-antiquark pairs in the QGP. A distinctive feature of quarkonium is that its relevant timescales depend on the size of the bound state, making the hierarchy of timescales particularly important. We then review the derivation and structure of master equations, focusing on their Lindblad form and the effective field theory description of quarkonium. We discuss color-singlet and color-octet transitions, decoherence, and heavy-quark recoil, together with their implications for quarkonium dissociation and in-medium relaxation. We also discuss the connections between the master equation approach and other descriptions, including complex potentials, stochastic potentials, and Boltzmann transport equations, as well as semiclassical approximations.

\end{abstract}

\section{Introduction}\label{chap1:sec:introduction}

\subsection{Quarkonium as a probe of the medium}
Quarkonium, a bound state of a heavy quark and its antiquark, such as charmonium ($c\bar{c}$) and bottomonium ($b\bar{b}$), is one of the valuables probes of the quark-gluon plasma (QGP) created in the relativistic heavy-ion collisions. Several features make quarkonium a particularly valuable probe of the QGP. Since the heavy-quark mass $M$ is much larger than $\Lambda_{\rm QCD}$ and than the temperatures reached in heavy-ion collisions, heavy quark-antiquark pairs are produced almost exclusively in the initial hard scatterings, at early times, and they are not thermally produced in the medium in significant numbers. They therefore witness the whole evolution of the QGP. Moreover, since the relative velocity of the heavy quarks in the bound state is small, quarkonium is, to a good approximation, a non-relativistic system. This allows its in-medium dynamics to be formulated in terms of intuitive concepts such as a quark-antiquark potential and a Schr\"odinger equation, which can be connected to QCD through a variety of methods, including lattice QCD, perturbative thermal field theory, non-relativistic effective field theories (\cite{Bodwin:1994jh,Brambilla:2004jw}), and many-body approaches such as the $T$-matrix formalism (\cite{Zhao:2011cv}). Finally, the different quarkonium states have different sizes and binding energies, so they are expected to react differently to the medium, and their dileptonic decays provide an experimentally clean signal.

\begin{figure}
\begin{center}
\includegraphics[width=0.4\textwidth]{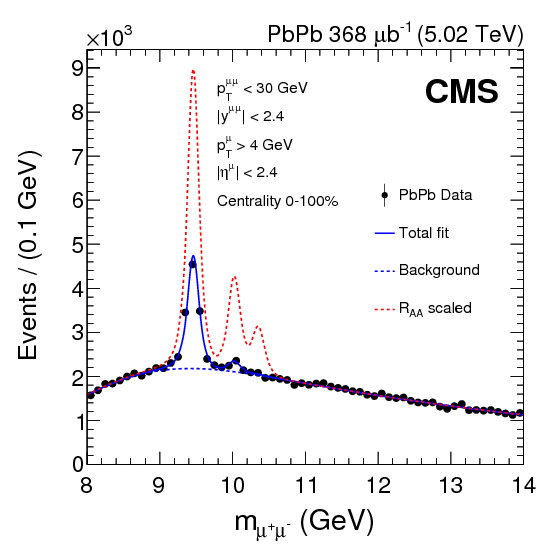}
\vspace{0cm}
\caption{ 
Sequential suppression of the $\Upsilon (1S)$, $\Upsilon(2S)$ and $\Upsilon(3S)$ states observed by the CMS experiment at the LHC.
Reproduced from \cite{CMS:2018zza}.
}
\label{fig:CMS_Upsilon}
\end{center}
\end{figure}

The experimental observable that is most commonly used to quantify the effect of the medium is the nuclear modification factor,
\begin{equation}
R_{AA} = \frac{N_{AA}}{\langle N_{\rm coll}\rangle\, N_{pp}}\,,
\label{eq:RAA}
\end{equation}
which compares the yield of a given state in nucleus-nucleus collisions, $N_{AA}$, with the yield in proton-proton collisions, $N_{pp}$, scaled by the average number of binary nucleon-nucleon collisions, $\langle N_{\rm coll}\rangle$. In the absence of any nuclear or medium effect one would have $R_{AA}=1$. A value smaller than one indicates suppression, although part of it can be due to cold nuclear matter effects (such as modifications of the parton distribution functions in nuclei) which are not related to the formation of a QGP. A pattern of sequential suppression, in which excited, more loosely bound states are more suppressed than the ground state, has been observed in the bottomonium sector at the LHC (\cite{CMS:2018zza,ATLAS:2022exb,ALICE:2020wwx}) (Fig.~\ref{fig:CMS_Upsilon}). Charmonium and bottomonium states have also been observed at RHIC (\cite{Adamczyk:2013tvk,PHENIX:2006gsi}).

\subsection{From color screening to the imaginary part of the potential}
The use of quarkonium as a probe of deconfinement was proposed in the seminal work of Matsui and Satz (\cite{Matsui:1986dk}). Their argument was based on the phenomenon of color screening: in a deconfined medium, the color charges of the light quarks and gluons screen the interaction between the heavy quark and antiquark, in close analogy with Debye screening in an electromagnetic plasma. The confining potential is then replaced by a short-range, Yukawa-like potential whose range is given by the inverse of the Debye mass $m_D$. When the Debye radius $r_D=1/m_D$ becomes smaller than the size of the bound state, the potential is no longer able to bind the pair, and quarkonium ``melts''. Since the Debye mass increases with temperature, each quarkonium state is expected to dissociate above a certain temperature, with larger states dissociating first. A suppression of the $J/\psi$ yield in heavy-ion collisions was thus proposed as a signature of QGP formation. This picture had a strong influence on the field, and led to a large body of work aimed at extracting in-medium potentials, typically from the free energy of a static quark-antiquark pair computed in lattice QCD (\cite{Digal:2001ue,Kaczmarek:2004gv,Mocsy:2007jz}), and at determining the dissociation temperatures of the different states. In parallel, quarkonium spectral functions were studied directly in lattice QCD (\cite{Asakawa:2003re,Datta:2003ww,Aarts:2010ek}).

\begin{figure}
\begin{center}
\includegraphics[width=0.25\textwidth]{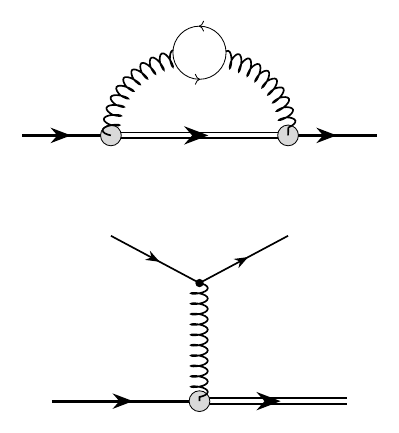}\;
\includegraphics[width=0.25\textwidth]{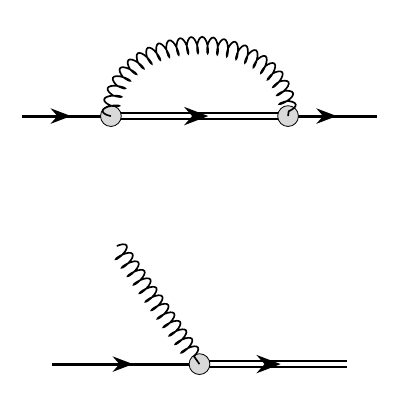}
\vspace{0cm}
\caption{ 
Left: the self energy of the quarkonium in the quark gluon plasma, with below the  amplitude of the corresponding processes,  soft (momentum exchanges, $q\sim m_D$) collisions of the quarkonium with the hard particles of the plasma (with momenta $k\sim T$). Right: the process of gluo-dissociation looks similar, but involves the direct absorbtion or emission of hard thermal gluons with momenta of the order of the temperature. In these diagrams, a wider single line represents a singlet configuration while a double line represents an octet configuration.}
\label{fig:Feyn}
\end{center}
\end{figure}

However, color screening is not the only mechanism by which a quarkonium state can be dissociated in a medium, and in many situations it is not the dominant one. Even when the screened potential still supports a bound state, the interaction with the medium can break it up. Early examples are gluo-dissociation, in which a quarkonium state absorbs a thermal gluon and transitions into an unbound color-octet pair (\cite{Bhanot:1979vb,Kharzeev:1994pz}), and the dissociation induced by inelastic scattering with the light partons of the medium, often called quasi-free dissociation (\cite{Grandchamp:2001pf}). A representation of these processes can be seen in Fig. \ref{fig:Feyn}. These processes give the bound state a finite thermal width and lead to its suppression already at temperatures well below the would-be melting temperature.

An important step forward in understanding these effects from first principles came from the work of Laine, Philipsen, Romatschke and Tassler (\cite{Laine:2006ns}), who calculated the correlator of the electromagnetic current involved in the dilepton production rate.
They obtained an explicit expression for this correlator using resummed hot QCD perturbation theory, and showed that it obeys a Schr\"odinger equation with a specific potential.
The surprising result was that this potential is complex: besides the expected Debye-screened real part, it has an imaginary part, which originates from the exchange of the space-like gluons between the heavy quark and antiquark. With increasing temperature, the effect of the imaginary part can become larger than the binding provided by the real part, thereby becoming the dominant mechanism for dissociation of the bound state.
In other words, dissociation may be primarily a dynamical, rather than a static, phenomenon. Similar conclusions were reached independently through the analysis of real- and imaginary-time correlators of a static pair (\cite{Beraudo:2007ky,Brambilla:2008cx}). These results connected the imaginary part of the potential with the dissociation processes discussed above: depending on the temperature and on the size of the bound state, it can be traced back to the scattering of the heavy quarks with the light partons of the medium or to the absorption of thermal gluons (\cite{Brambilla:2008cx,Escobedo:2008sy,Brambilla:2011sg,Brambilla:2013dpa}). Since the temperatures reached in heavy-ion collisions are not asymptotically large, a non-perturbative determination of the complex potential is also needed, and it has been pursued in lattice QCD (\cite{Rothkopf:2011db,Bazavov:2023dci}) as well as with other non-perturbative approaches (\cite{Noronha:2009da,Riek:2010fk,Hayata:2012rw}).

\begin{figure}
\begin{center}
\includegraphics[width=0.5\textwidth]{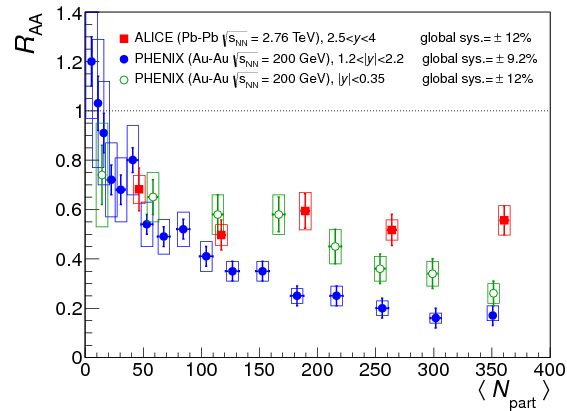}
\vspace{0cm}
\caption{ 
Nuclear modification factor of $J/\psi$ observed by the ALICE experiment at the LHC and by the PHENIX experiment at RHIC.
Reproduced from \cite{ALICE:2012jsl}.
}
\label{fig:ALICE_jpsi}
\end{center}
\end{figure}

\subsection{Recombination}

Dissociation is not the whole story. In a medium, an unbound heavy quark and antiquark can also form a bound state again, a process known as recombination or regeneration. Recombination becomes especially important for charmonium at high collision energies, where many $c\bar c$ pairs are produced in a single central collision (\cite{Matsui:1987ia,Braun-Munzinger:2000csl,Thews:2000rj}). The comparison of the $J/\psi$ nuclear modification factor measured at RHIC and at the LHC, which is larger at the LHC despite the higher temperatures reached there (\cite{ALICE:2012jsl}), is regarded as strong evidence of the importance of regeneration (Fig.~\ref{fig:ALICE_jpsi}). In the statistical hadronization model, charmonium is assumed to be formed only at the chemical freeze-out, from charm quarks that have thermalized in the medium (\cite{Braun-Munzinger:2000csl,Andronic:2017pug}), while in semiclassical transport models dissociation and regeneration take place continuously during the evolution of the fireball and are described by rate equations or Boltzmann-type equations (\cite{Grandchamp:2001pf,Thews:2000rj}).

It is useful to distinguish between two kinds of recombination. In \emph{uncorrelated} recombination, the heavy quark and antiquark that form the bound state were originally produced in different hard scatterings. This process requires a large number of heavy-quark pairs per event and is the one at work in the scenarios mentioned in the previous paragraph; it is mostly relevant for charmonium at the LHC, while it is expected to be small for bottomonium, given the much smaller number of $b\bar b$ pairs produced. In \emph{correlated} recombination, instead, the quarkonium is formed again by the same quark and antiquark that were produced together in a given hard scattering, which, after being dissociated, have not drifted too far apart from each other. Correlated recombination can be relevant even when only one heavy quark pair is present in the event and, therefore, also for bottomonium. It arises from the fact that as the quark and antiquark  fly apart as  a color-octet pair, their interaction with the medium can bring them  back into a color singlet, albeit with a low probability. As we will see, the open quantum system framework provides a natural way of describing dissociation and both kinds of recombination consistently, within the same evolution equation. 

\subsection{From complex potentials to open quantum systems}

The discovery of the imaginary part of the potential raised the question of what its physical meaning is, and how it should be used in phenomenology. The in-medium correlator of a heavy quark-antiquark pair computed in the works mentioned above (\cite{Laine:2006ns,Beraudo:2007ky}), satisfies, in the appropriate limits, a Schr\"odinger equation with a complex potential. This led to a number of phenomenological studies in which the evolution of quarkonium in the QGP was described by a Schr\"odinger equation with a non-Hermitian Hamiltonian, or by rate equations whose rates were obtained from the imaginary part of the potential (\cite{Strickland:2011mw,Nendzig:2014qka,Krouppa:2015yoa}). In such an approach, the norm of the wave function is not conserved, and its decay is interpreted as the probability that the quarkonium state has been dissociated.

This picture, however, raises some conceptual issues. A non-Hermitian evolution does not conserve probability, so the information about what happens to the heavy quark and antiquark once the bound state has been dissociated is lost. As a consequence, recombination, in particular correlated recombination, cannot be described. In fact,  the imaginary part of the potential encodes the fact that the medium induces random fluctuations in the potential felt by the heavy quarks, and the decay of the time-ordered correlator reflects the loss of quantum coherence of the pair induced by these fluctuations (\cite{Akamatsu:2011se}), which does not necessarily coincide with its dissociation.

At this point, we note that the quantity that is related to the number of quarkonium states measured at the end of the evolution is the probability of finding the heavy quark-antiquark pair in a given bound state. All the information needed to compute it is contained in the reduced density matrix of the heavy quark-antiquark pair, obtained by tracing out the degrees of freedom of the medium from the density matrix of the full system. The evolution of the reduced density matrix involves all possible time-orderings, as is natural in the Schwinger-Keldysh formalism of real-time thermal field theory. Studying how this object evolves in time, several groups found that its evolution equations are precisely \emph{master equations} in the sense of the theory of open quantum systems (\cite{Breuer:2007juk}): the heavy quark-antiquark pair plays the role of the system, and the QGP the role of the environment. In appropriate limits, in which the environment correlation time is much smaller than the relevant time scales of the system, these master equations become Markovian and can be written in the Lindblad form (\cite{lindblad1976generators,gorini1976completely}), which guarantees that the density matrix remains positive and that its trace is conserved (\cite{Borghini:2011ms,Akamatsu:2012vt,Akamatsu:2014qsa,Katz:2015qja,Brambilla:2016wgg,Brambilla:2017zei,Blaizot:2017ypk,Yao:2018nmy}). In this framework, the imaginary part of the potential appears as one of the ingredients of the master equation, related to the noise induced by the medium, but it is accompanied by other terms that ensure the conservation of probability and that describe the transitions between color-singlet and color-octet states and, hence, both dissociation and correlated recombination. Depending on the scales involved, the master equations can also describe dissipation, that is, the approach of the heavy quarks to thermal equilibrium with the medium, and in the semiclassical limit they reduce to Langevin or Boltzmann equations for the heavy quarks and the bound states (\cite{Blaizot:2017ypk,Yao:2018nmy}).

The open quantum system approach has developed into an active field of research in the past decade, drawing on perturbative thermal field theory, effective field theories (EFTs), lattice QCD inputs, hydrodynamic descriptions of the medium, and numerical methods originally developed in quantum optics, such as the quantum trajectories algorithm (\cite{Brambilla:2020qwo}).
In practice, state-of-the-art computations of quarkonium suppression assume that the initial state of the heavy quarks at the time of medium formation is known. This information is encoded in the initial density matrix of the heavy particles, which is often taken to correspond to a pure state. Later, the medium starts to expand and cool down. This expansion is faster at first and progressively slows down. Eventually, the mean free path of the particles becomes larger than the size of the medium. At this point, called freeze-out, the medium disappears. Therefore, quarkonium states that are present at freeze-out will subsequently behave as if they were in vacuum. In order to compute the number of bound states present just after freeze-out, we need to evolve the initial density matrix of quarkonium, using the master equation, until the freeze-out time. 

This is not the whole story. Many of the decay channels of quarkonium have lifetimes that are much longer than that of the medium. These decays occur in heavy-ion collisions in essentially the same way as they do in pp collisions. They also influence the number of quarkonium states of each species that are ultimately detected. For example, a $\Upsilon(2S)$ state that has survived the medium can decay after freeze-out through the channel $\Upsilon(2S)\to\Upsilon(1S)+\pi\pi$ and subsequently be detected as an $\Upsilon(1S)$. This effect is called feed down (\cite{Strickland:2011aa}).

In summary, in order to compute the nuclear modification factor, we need to evolve the initial density matrix of quarkonium, using the master equation, up to the freeze-out time. Afterwards, feed-down effects must be taken into account. 
In this review, we focus on the master equation. However, it is important to keep in mind that phenomenological results depend on many other aspects as well. A review of phenomenological aspects of quarkonium suppression that takes into account all these effects and how they interact can be found in (\cite{Andronic:2024oxz}).

The next section in this review, section~\ref{sec:basics_oqs}, presents general aspects of the open quantum system framework. Next in section~\ref{sec:regimes_quarkonia}, we discuss various regimes and effective field theories that are relevant for quarkonium in a medium. In section~\ref{sec:master_quarkonia}, we focus on the quantum Brownian regime. The quantum optical regime is discussed in section~\ref{sec:boltzmann_quarkonia}. Finally, we give a summary and outlook.

\section{Basics of open quantum systems}
\label{sec:basics_oqs}

The goal of open quantum systems is to describe the dynamics of a physical system which   is (weakly) coupled to some ``environment'' (see \cite{Breuer:2007juk} for a general introduction).
In our particular application, the system corresponds to the heavy-quark sector, while the environment is the quark-gluon plasma (QGP).

The open quantum system description   relies on the separation of the total Hamiltonian into the following generic form
\beq\label{eq:Hgeneric}
H=H_Q+H_1+H_{\rm pl},
\eeq
where $H_Q$ describes the dynamics of the heavy quarks in the absence of the plasma, $H_{\rm pl}$ is the Hamiltonian of the plasma in the absence of the heavy quarks, and $H_1$ is the interaction between the heavy quarks and the plasma constituents. The heavy quarks are treated as non relativistic particles, and the spin degree of freedom is ignored: the state of a heavy quark is then entirely specified by its position and color. When a heavy quark-antiquark pair forms a bound state, the corresponding states are specified by the quantum numbers of the bound states, including the color state which can be either singlet or octet. 

The goal of the open quantum system approach is to obtain  an effective theory for the heavy quark dynamics, obtained by eliminating the plasma degrees of freedom. This can be achieved in various ways, in particular using master equations, or path integrals leading to the  Feynman-Vernon influence functional technique (\cite{feynman1963theory}).

\subsection{Master equations for reduced density matrix}
\label{sec:master_eq}
The dynamics of the heavy quarks and antiquarks in interaction with a quark-gluon plasma  can be formulated in the Hilbert space
\begin{align}
    \mathcal{H} = \mathcal{H}_Q \otimes \mathcal{H}_{\text{pl}},
\end{align}
product  of the Hilbert spaces of the heavy quarks and their antiquarks, and that of the quark-gluon plasma, $\mathcal{H}_Q$ and $\mathcal{H}_{\text{pl}}$, respectively.
The physical state of the total system is described by the density matrix ${\cal D}(t)$, which evolves unitarily according to the von Neumann equation,
\begin{align}
\frac{d}{dt}{\cal D}(t) = -i\left[H, {\cal D}(t) \right],
\end{align}
with the Hamiltonian $H$ given in Eq.~(\ref{eq:Hgeneric}). All the observables attached to the heavy quark system can be calculated with the help of the reduced density matrix, obtained by tracing out the plasma degrees of freedom,
\begin{align}
{\cal D}_Q(t) = {\rm Tr}_{\text{pl}} {\cal D}(t).
\end{align}
Thus, the expectation value of any  observable observable $\mathcal O_Q$  of $\mathcal{H}_Q$ 
can be obtained as 
\begin{align}
\langle\mathcal O_Q\rangle(t)
&= {\rm Tr}\left[{\cal D}(t)\mathcal O_Q\right]
= {\rm Tr}_Q\left[\left({\rm Tr}_{\text{pl}} {\cal D}(t)\right)\mathcal O_Q\right]= {\rm Tr}\left[{\cal D}_Q(t)\,\mathcal O_Q\right].
\end{align}
An initial-value problem can be set up, where initially  the system and its environment are  uncorrelated, so that the initial density matrix ${\cal D}(0)$ factorizes
\begin{align}
{\cal D}(0) = {\cal D}_Q(0)\otimes{\cal D}_{\text{pl}}(0).
\end{align}

Various methods have been developed to obtain the time evolution of ${\cal D}_Q(t)$. On general grounds, we may expect that eventually the quark system, when in contact with the quark-gluon plasma in thermal equilibrium at some temperature $T$, will reach a state of equilibrium at the same temperature. We shall call $\tau_R$ the characteristic time associated to this approach to equilibrium and refer to it as the relaxation time. We shall be interested in the evolution of the quark system over times which are at least of this order of magnitude. 
We shall then assume that the perturbation caused to the plasma by its interaction with the heavy quarks relaxes on a  time scale $\tau_{\text{pl}}$ much shorter than $\tau_R$, Under such conditions,  the reduced density matrix ${\cal D}_Q(t)$ is expected to obey Markovian dynamics described by a master equation of the form 
\begin{align}
\frac{d}{dt}{\cal D}_Q(t) = \mathcal L[{\cal D}_Q(t)],
\end{align}
where $\mathcal L$ is a Liouvillian superoperator. Examples of explicit expressions of such superoperators will be given below.

A more explicit form of the equation is obtained when the  system-environment interaction is given a perturbative treatment. 
Turning to the interaction picture in which the system-environment interaction is treated as a perturbation, we obtain the following evolution equation for the  density matrix 
\begin{equation}
    \frac{d{\cal D}_I(t)}{dt}
    =-i[H_I(t),{\cal D}_I(t)]\,.
\end{equation}
By formally integrating this equation and injecting the solution back into it, we get the equivalent form 
\begin{equation}\label{eq:secondH1}
    \frac{d{\cal D}_I(t)}{dt}
    =-i[H_I(t),{\cal D}_I(0)]-\int_0^t dt_1 [H_I(t),[H_I(t_1),{\cal D}_I(t_1)]]\,.
\end{equation}
If we were to substitute ${\cal D}_I(0)$ to ${\cal D}_I(t_1)$ in the right hand side of this equation, we would get second order time-dependent perturbation theory.  A better approximation, commonly referred to as the Born approximation, consists in assuming the following factorized form for the density matrix at time $t_1$, 
\begin{equation}
{\cal D}_I(t_1)\approx
{\cal D}_{Q,I}(t_1)\otimes{\cal D}_{\text{pl}}(0)\,,
\end{equation}
in line with weak coupling since the correction to ${\cal D}_{\text{pl}}(0)$ are of second order in $H_I$. 
We then make the Markov approximation by replacing
${\cal D}_{Q,I}(t_1)$ with ${\cal D}_{Q,I}(t)$, which is justified by the assumption that  the reduced density matrix evolves slowly compared with the environmental degrees of freedom, $\tau_R\gg\tau_{\text{pl}}$. 
After taking the trace over the environment, one finds that the first term on the right-hand side of Eq.~(\ref{eq:secondH1})  gives a contribution that can generally be absorbed into a redefinition  of the system Hamiltonian.
Thus, within the Born-Markov approximation, we obtain
\begin{align}
\label{eq:master_BM}
\frac{d{\cal D}_{Q,I}(t)}{dt}
= -\int_0^{\infty} ds {\rm Tr}_{\text{pl}}\left[H_I(t),\left[H_I(t-s), {\cal D}_{Q,I}(t)\otimes{\cal D}_{\text{pl}}(0)\right]\right].
\end{align}
With an explicit decomposition of the system-environment interaction of the form 
$H_I= \sum_i V_Q^{(i)}\otimes V_{\text{pl}}^{(i)}$, the master equation becomes
\begin{align}
\label{eq:master_BM2}
\frac{d}{dt}{\cal D}_{Q,I}(t) &=
\int_0^{\infty} ds \sum_{i,j} \langle V_{\text{pl}}^{(i)}(t)V_{\text{pl}}^{(j)}(t-s) \rangle
\left[
V_Q^{(j)}(t-s){\cal D}_{Q,I}(t), V_Q^{(i)}(t)\right]
+ {\rm h.c.},
\end{align}
where 
\beq\label{eq:correlatorV}
\langle V_{\text{pl}}^{(i)}(t)V_{\text{pl}}^{(j)}(t-s) \rangle = {\rm Tr}_{\text{pl}}\left({\cal D}_{\text{pl}}(0)V_{\text{pl}}^{(i)}(t)V_{\text{pl}}^{(j)}(t-s)\right)
\eeq 
is a correlator that encodes the entire information about the plasma. In particular this correlator decays on a time scale of order $\tau_{\text{pl}}$ so that the $s$ integration is effectively limited to times $s$ of this order of magnitude, i.e. $s\lesssim \tau_{\text{pl}}$. The equation above is known as  the Redfield equation.

\begin{figure}
\begin{center}
\includegraphics[width=\textwidth]{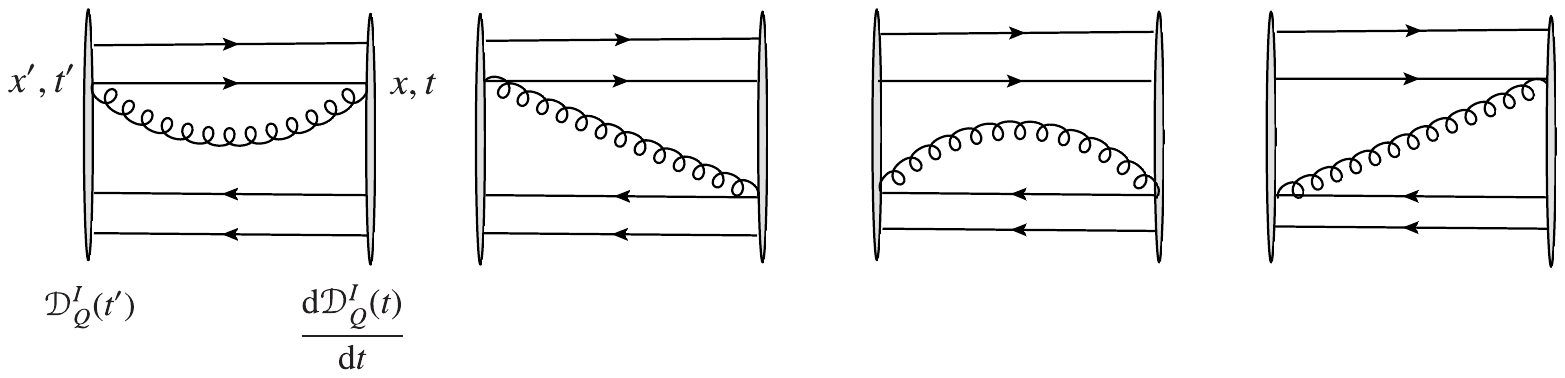}
\vspace{-6cm}
\caption{These four diagrams are in one-to-one correspondence with the four terms in  Eq.~(\ref{eq:master_BM2}). The time flows from left to right.
The two upper lines represent the quark and the antiquark propagating from  $t'$ to $t$, while the lower lines represent the same particles  propagating from $ t$ to $t'$. The gluon lines represent the plasma correlator $\Delta(t-t')$. Each of these diagrams actually stands for four diagrams differing in where the gluon is attached to the heavy quark lines (two possibilities at each end). In the Markov approximation  one ignores the small change of the reduced density matrix during the duration $|t-t'|$ of the gluon exahange, and one substitutes ${\cal D}(t')\mapsto {\cal D}(t)$.}
\vspace{-0.25in}
\label{fig:Ws0}
\end{center}
\end{figure}

As a specific  example of interaction of the factorized form given above, consider $H_1=\int_\r \sum_a n^a(\r) A_0^a(\r)$ that describes the interaction of the color charge $n^a(\r)$ carried by the heavy quarks with the gauge field $A_0^a(\r)$. Then the correlator takes the form $\delta^{ab} \Delta(\r-\r',t-t') = \langle A_0^a(\r,t)A_0^b(\r',t') \rangle$ with various boundary conditions and the interaction between the heavy quarks and the plasma can be pictured as resulting from gluon exchanges. See Fig.~\ref{fig:Ws0}.

Another useful form of the master equation is the Gorini-Kossakowski-Sudarshan-Lindblad equation, commonly referred to as the Lindblad equation (\cite{lindblad1976generators, gorini1976completely}).
\begin{align}
\frac{d}{dt}{\cal D}_Q(t)
= -i[H_Q', {\cal D}_Q(t)]
+ \sum_{\mu}
\left(
L_{\mu}{\cal D}_Q(t) L_{\mu}^{\dagger}
- \frac{1}{2}L_{\mu}^{\dagger}L_{\mu}{\cal D}_Q(t)
- \frac{1}{2}{\cal D}_Q(t) L_{\mu}^{\dagger}L_{\mu}
\right).
\end{align}
The advantage of this equation is that it preserves the positivity and the trace of the reduced density matrix ${\cal D}_Q(t)$ during the evolution (which is not garanteed by the Redfield equation). A second advantage is that its solution lends itself to powerful numerical techniques. 
In the Lindblad equation, $L_{\mu}$ is called a jump operator (generally time-independent), while $H_Q'=H_Q + \Delta H_Q$ generally differs from the system Hamiltonian $H_Q$ due to the interaction with the environment.
The terms involving the jump operators are called the dissipator.
By writing the Lindblad equation as
\begin{align}\label{eq:Lindblad}
\frac{d}{dt}{\cal D}_Q(t)
= -iH_{\rm eff}{\cal D}_Q(t) + i {\cal D}_Q(t)H_{\rm eff}^{\dagger}
+ \sum_{\mu} L_{\mu}{\cal D}_Q(t) L_{\mu}^{\dagger},\quad
H_{\rm eff} = H_Q' - \frac{i}{2}\sum_{\mu}L_{\mu}^{\dagger}L_{\mu},
\end{align}
the connection to the non-Hermitian evolution becomes clear.
It is the jump process $\sum_{\mu} L_{\mu}{\cal D}_Q(t) L_{\mu}^{\dagger}$ that distinguishes the Lindblad dynamics from the non-Hermitian dynamics with $H_{\rm eff}$.

\subsection{Influence functional formalism}

An alternative formulation to that of the master equations can be given in terms of  path integrals. These provide a useful framework for describing open quantum systems, and the approach dates back  to \cite{feynman1963theory}, and major contribution from the work by Caldeira and Legget (\cite{Caldeira:1982iu}).
The path-integral formulation is particularly useful for obtaining a semiclassical approximation to the system dynamics.

We assume that the system contains a fixed number, $N_Q$, of heavy quarks (and, in general, an equal number of antiquarks). 
To be specific, we shall represent the reduced density matrix ${\cal D}_Q={\rm Tr}_{\rm pl} {\cal D}$ in  the coordinate basis. A typical question one may ask is  the following: Given a set of heavy quarks at position $\X_i$ at time $t_i$, where $\X$ denotes collectively the set of coordinates of the quarks and antiquarks (temporarily ignoring color),  what is the probability $P(\X_f, t_f|\X_i, t_i)$ to find them as position $\X_f$ at time $t_f$?  This probability  is given by the square of the amplitude $\langle\X_f,t_f|\X_i,t_i\rangle$,  
\beq\label{probability0}
P(\X_f, t_f|\X_i, t_i) =\left| \langle\X_f,t_f|\X_i,t_i\rangle\right|^2=\bra{\X_f}{\cal D}_Q(t_f)\ket{\X_f},
\eeq
that is by a specific matrix element of the reduced density matrix. 
The influence functional technique provides an expression for this matrix element in terms of a path integral. Indeed, the amplitude $\langle\X_f,t_f|\X_i,t_i\rangle$ can be expressed as an ordinary Feynman path integral
\beq
\langle\X_f,t_f|\X_i,t_i\rangle=\int [\rmd \X(t)][\rmd A]\rme^{S[X,A]},
\eeq
where the path integration is carried over the paths $\X(t)$,  and $[\rmd A]$ represents symbolically the integration over the plasma degrees of freedom. 
Because we need to take the modulus squared of this amplitude, that is take the product of the amplitude  and its complex conjugate, the product of the two corresponding path integrals can be conveniently expressed as a single path integral along a Schwinger-Keldysh contour. The final result obtained after integrating the plasma degrees of freedom, takes the  form
\beq\label{probability1b}
P(\X_f, t_f|\X_i, t_i) =\int_{\cal C} D\X\;\rme^{iS_0[\X]}\, \rme^{i\Phi[\X]},
\eeq
where $S_0$  is the action of free heavy quarks, and where   $\Phi[\X]$, the influence functional, is  entirely determined by the  plasma correlator $\Delta(t_x-t_y,\x-\y)$.  The problem of calculating the probability $P(\X_f, t_f|\X_i, t_i)$ has been reduced  to that of calculating an ``ordinary'' Feynman path integral (on a Schwinger-Keldysh contour),   which is    difficult to evaluate in general.\footnote{The analogous path integral for a single heavy quark in an abelian plasma has been evaluated in (\cite{Beraudo:2010tw}). However, this evaluation was performed in Euclidean space. An analytic continuation is needed to recover the real time information, and procedures to do so numerically are not without ambiguities.} However, at least in the abelian case, this constitute a convenient starting point for  semi-classical approximations leading to  Fokker-Planck equations and their  associated Langevin equations (see below)

In the case where an infinitely massive $Q \bar Q$ pair is present in the system, a simple analytic expression for $\Phi$ is obtained at  second order in the perturbation of $H_1$.
After Fourier transforming the coordinates, 
\beq
\Phi[\r-\bar\r,t ] =2{g^2} \int\frac{\rmd \omega}{2\pi} \int\frac{\rmd \k}{(2\pi)^3} \frac{1-\cos(\omega t)}{\omega^2}  \Delta(\omega,\k)\left[1  -\rme^{i\k\cdot (\r-\bar\r)}  \right],\qquad (M\to\infty),
\eeq\label{eq:influence0}
where $\Delta(\omega,\k)$ is the Fourier transform of the time-ordered propagator,  $t=t_f-t_i$, and $\r$ denotes the coordinate of the quark and $\bar r$ that of the antiquark.
In this case, from the point of view of the heavy quarks, which do not move in the $M\to\infty$ limit,  the response of the plasma occurs on an infinitesimally short time. From the plasma perspective, looking a the heavy quark  dynamics on time scales $t\gg \tau_{\text{pl}}$ means effectively filtering the static response. This can be seen from the expression given above. The large time limit means $t m_D\gg 1$. By taking into account that $\Delta(\omega,\k)$ is a smooth function of $\omega$ which dies out when $\omega\gtrsim m_D$, we may evaluate the $\omega$ integral by using the asymptotic relation $(1-\cos\omega t)/\omega^2\sim \pi t\delta(\omega)$, and get
\beq\label{eq:Phiinfluence}
\Phi[\r-\bar\r,t ]= t\,\int\frac{\rmd \k}{(2\pi)^3} \left[1  -\rme^{i\k\cdot (\r-\bar\r)}  \right] \Delta(0,\k).
\eeq 
Thus, at large time, the influence functional is dominated by the zero frequency part of the response function of the plasma. This result is general and not limited to the influence functional approach. In the approach based on a master equation for the density matrix, the fact that the response of the plasma is fast compared to the dynamics of the heavy quark is a key factor allowing us to derive a Markovian approximation. 
As we shall see later, this static response approximation holds when the temperature, or more precisely the Debye mass, is large compared to the binding energy or to the distances between successive energy levels. When this is not the case, finite frequency corrections need to be implemented. 

\subsection{Typical medium effects}
\label{sec:typical_medium_eff}

\begin{figure}[!hbt]
\begin{center}
\quad\includegraphics[width=0.45\textwidth]{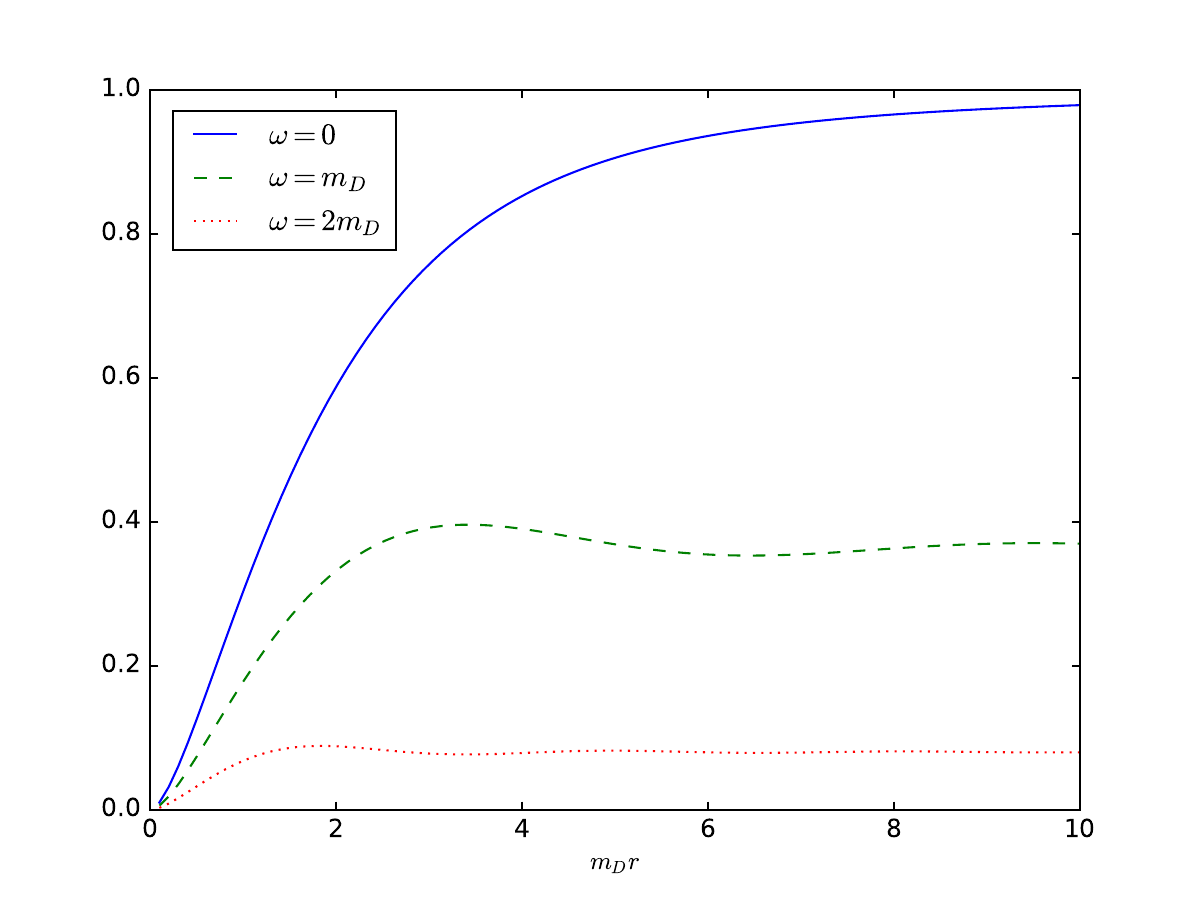}
\vspace{-0cm}
\caption{The function $(4\pi/Tg^2) (W(\omega,r)-W(\omega,0))$ as a function of $r \,m_D$ for $T=m_D$. From  \cite{Blaizot:2018oev}.  } \vspace{-0.25in}
\label{fig:WsE}
\end{center}
\end{figure}

In the static limit just discussed, the influence functional is linear in $t$ and the integral in Eq.~\eqref{eq:Phiinfluence} can be interpreted as a ``potential''.
It generically takes the form (\cite{Laine:2006ns,Beraudo:2007ky})
\beq
\Delta(\omega=0, {\boldmath r})&=&-V({\boldmath r})-i W({\boldmath r})\nn
&=& -\alpha C_F \frac{\rme^{-m_D\, r}}{r} + 2i\alpha C_FT\int_0^{\infty}\frac{xdx}{(x^2+1)^2} \frac{\sin(xrm_D)}{xrm_D}.
\eeq
In these equations, $V(r)$ is the screened potential and $W(r)$ is the so-called imaginary potential. This formula encapsulates  the two major physical effects of the medium on the heavy quark dynamics: the screening of the real potential between heavy quarks, and the effect of collisions, accounted for by the imaginary part.  
Physically, one may interpret $W$ as reflecting the effects of collisions of the heavy quarks with the plasma constituents (\cite{Beraudo:2007ky}). It is convenient to set
$\Gamma(\r)=W(r)-W(0)=\alpha C_F T \phi(m_D r)$, where $\Gamma(\r)$ may be interpreted as a collision rate. The dimensionless function $\phi(x)$ is plotted in Fig.~\ref{fig:WsE} (full line).  At large distance, $\phi\sim 1$,  $\Gamma\sim \alpha T$  is twice the damping rate of a single heavy quark. At short distance, however, interferences produce a cancellation. Indeed, when the $Q\bar Q$ separation is too small, the charge of the individual heavy quarks are not resolved by the typical fluctuations of the plasma color fields.  The $Q\bar Q$ pair behaves then as a small color neutral  dipole which propagates in the plasma without interacting.  In this regime, $\phi(x)$ exhibits the characteristic behavior $\phi(x)\sim -x^2 \ln x$.  

\vspace{-0cm}

The complex potential, as introduced before, takes into account the effect of the collisions in the regime where the Debye mass is large compared to the binding energy. In this regime, the (small) exchanges of energy between the heavy quarks and the plasma do not play any role, and the heavy quark dynamics involve effectively only the static response of the plasma. However when $m_D\lesssim E$, energy exchange needs to be taken into account explicitly. As discussed in \cite{Blaizot:2018oev}, this can be achieved by allowing the potential to acquire a frequency dependence. Thus one defines an energy dependent 
 ``potential'' $W(\omega,{\boldsymbol r})$, viz. 
\beq
W(\omega,{\boldsymbol r})-W(\omega,0)=g^2N(\omega)\int\frac{\,d^3q}{(2\pi)^3}\sigma(\omega,{\bf q})\left(1-\rme^{i\q\cdot{\boldsymbol r}}   \right),
\label{eq:ImVresum}
\eeq
where $\sigma(\omega,\q) =\Delta^>(\omega,{\bf q})-\Delta^<(\omega,{\bf q})$ is the (longitudinal) gluon spectral function, and $N(\omega)$ the Bose statistical factor, $N(\omega)=(\rme^{\omega/T}-1)^{-1}$.
Note that as $\omega\to 0$,  $W(\omega,{\boldsymbol r})$ reduces to $W({\boldsymbol r})$ since, in this limit, $N(\omega)\sim T/\omega$, and $T\sigma(\omega,\q)/\omega\to \Delta^<(0,\q)$. A plot of $W(\omega,r)$ is shown in 
Fig.~\ref{fig:WsE} for  $T=m_D$. One sees there that the energy dependence entails a sizeable reduction of the imaginary potential.  Phenomenological  consequences are analyzed in  (\cite{Blaizot_2021}).

\subsection{Two regimes of the open quantum systems}

In the literature, two approaches are commonly used to further simplify the right-hand side of Eq.~\eqref{eq:master_BM2}, corresponding to two different hierarchies of time scales (Table \ref{tab:regimes}).
In the interaction picture, the system operator $V_Q^{(i)}(t)$ evolves according to the system Hamiltonian, with a typical time scale $\tau_Q$.
In the quantum Brownian regime, one assumes $\tau_Q\gg\tau_{\rm pl}$, so that the system operators vary slowly over the correlation time of the environment $\tau_{\text{pl}}$. 
The operators $V_Q^{(i)}(t-s)$ can then be expanded in powers of the short time $s$, which is weighted by the environmental correlation functions. This expansion is often referred to as a gradient expansion. 
In this regime, the reduced dynamics is naturally described in terms of the canonical variables.

In the quantum optical regime, one has instead $\tau_{\text{pl}}\lesssim\tau_Q$, so that a gradient expansion is no longer possible. In this regime, the time evolution of the system operators consists of a discrete set of oscillatory contributions $\sim \rme^{iE_{nm} t}$, with $E_{nm}=E_n-E_m$ the Bohr frequencies of the system. In this regime, the system energy eigenstates typically provide the preferred basis for the reduced density matrix. The time integration in Eq.~\eqref{eq:master_BM2} can then be performed, using for instance the so-called  rotating-wave approximation. In the long time behavior, with $\tau\sim \tau_R\gg \tau_Q$, this time integration projects the frequencies entering the plasma correlator onto the Bohr frequencies of the system, in agreement with the energy conservation of the respective transitions. 

Further details on these two regimes can be found in \cite{Breuer:2007juk}. It is also worth mentioning the Universal Lindblad Equation \cite{Hammou:2026ecw}, a recent approach that interpolates between the two regimes.

\begin{table}[t]
    \centering
    \begin{tabular}{l|l}
    \hline
    & \hspace{3cm} Time scale hierarchies \\ \hline
    Quantum Brownian regime &  $\tau_R \gg \tau_{\rm pl}$ (Markov approximation)  \quad  $\tau_Q \gg \tau_{\rm pl}$ (Derivative expansion)  \\  
    Quantum optical regime & $\tau_R \gg \tau_{\rm pl}$ (Markov approximation)   \quad $\tau_Q \lesssim \tau_{\rm pl}$ (Rotating wave approximation)\\
    \hline
    \end{tabular}
    \caption{Two regimes of open quantum systems and their corresponding time scale hierarchies.
    In standard textbooks, $\tau_R\gg\tau_Q$ is required for the rotating wave approximation (\cite{Breuer:2007juk}). 
    Our definition of the quantum optical regime is consistent with the standard definition because $\tau_R\gg\tau_{\rm pl}\gtrsim \tau_Q$, but is more restrictive.}
    \label{tab:regimes}
\end{table}

\section{Regimes and effective field theories for quarkonium in the medium}
\label{sec:regimes_quarkonia}
\subsection{Relevant time scales for quarkonium in medium}

In the previous section, we introduced three time scales, namely, the plasma correlation time $\tau_{\rm pl}$, the system relaxation time $\tau_R$, and the system's intrinsic time scale $\tau_Q$.
In this section, we discuss the characteristic scales relevant to heavy quarkonium.

\subsubsection{Intrinsic time scale of quarkonium}

Quarkonium is a bound state of a heavy quark and antiquark. Since the heavy quark mass $M$ is much larger than $\Lambda_{\mathrm{QCD}}$, its production can be described perturbatively. However, bound state formation involves lower energy scales and requires an EFT description. In the absence of medium interactions, the formation time is characterized by the inverse binding energy $1/E$.
The mass of heavy quarkonium bound states lies very close to open heavy flavour threshold, implying that the binding energy, $E$, is much smaller than $M$. At the same time, $M\gg E$ implies that the tri-momentum lies between the mass and the binding energy scale, $M\gg p\gg E$. In other words, quarkonium is a non-relativistic system. This piece of information will be later crucial to determine the Hamiltonian that is used to model the medium-quarkonium interaction. For the moment, let us just mention that the speed at which the wave function of quarkonium evolves in the absence of medium interaction is controlled by the binding energy. In practice, the time scale that actually appears in computations is the inverse of the energy difference between the initial and final state of a given transition. In  the terminology introduced before, the system time scale is
\begin{equation}
    \tau_Q\sim\frac{1}{\Delta E}\,.
\end{equation}

\subsubsection{Correlation time of the medium}
Now, let us discuss the energy and time scales associated from the presence of a thermal bath of gluons and light quarks. In a weakly-coupled plasma, in which the coupling constant $g$ is small, a hierarchy of medium-induced energy scales appear. The bulk of the energy density of a hot plasma is given by particles with an energy of the order of the temperature, $T$. Even if the coupling constant $g$ is small, low energy particles are strongly affected by the medium. This induces a new energy scale, $gT$. To accurately describe the behaviour of a particle with such an energy, we need to perform the so-called Hard Thermal Loop (HTL) resummation (\cite{Frenkel:1989br,Taylor:1990ia,Braaten:1989mz}). A consequence of this, which is crucial for quarkonium physics, is the screening of static chromoelectric fields at distances larger than the Debye radius, $r_D=1/m_D\sim 1/gT$, where $m_D$ is the Debye screening mass. Indeed, in the seminal paper of \cite{Matsui:1986dk}, the mechanism responsible for quarkonium suppression was screening. Note that a bound state can exist only if $r\sim 1/p\lesssim r_D$. Finally, a third energy scale induced by the medium is $g^2T$. It can be shown, that the physics of the degrees of freedom with this energy is non-perturbative even in the limit $g\to 0$ (\cite{Linde:1980ts,Appelquist:1981vg}).

Having said this, now the question is what is the relevant medium time scales, $\tau_{\rm pl}$. That is, the lifetime of medium correlations. In general, it would be of the order of the relevant medium energy scale considered, $1/T$ or $1/gT$.
The relevant plasma time scale depends on the size of the quarkonium state in the medium. 
When the quarkonium is close to dissociation and its size is comparable to the screening length, $r\sim r_D$, the relevant gluonic modes have a characteristic momentum scale of order $gT$. 
The corresponding plasma correlation time is therefore $\tau_{\rm pl}\sim 1/gT$. 
On the other hand, for quarkonium with a size of order $r\sim 1/T$ or smaller, the relevant gluonic modes have a characteristic energy scale of order $T$, and hence $\tau_{\rm pl}\sim 1/T$. 
In summary, 
\begin{equation}
    \tau_{\rm pl}\sim\left\{\begin{aligned}
        &\frac{1}{gT} && (r\gtrsim r_D)\\
        &\frac{1}{T} && (r\ll r_D)
    \end{aligned}\right.
\end{equation} 
It must also be noted that the distinction between the scales $T$ and $gT$ is, to a certain degree, academic. 
In a realistic scenario, the coupling constant is not small $g\sim 2$.
While this may question the very validity of the HTL resummation, it is in generally observed that the HTL approach is able to qualitatively describe the physics of the quark-gluon plasma since it contains many phenomena that are expected to be present also in a strongly-coupled plasma.

\subsubsection{Relaxation time of quarkonium}
The relaxation time of quarkonium is the time scale over which the system dynamics is significantly affected by the environment after the system is brought into contact with the medium.
In terms of the Lindblad equation, it is the time scale at which the dissipator becomes relevant. 
In the case of quarkonium, it coincides with the inverse of the thermal decay width and can be identified with the decoherence time scale. 
Hereafter, we refer to the decoherence time scale as $\tau_R$.
Note that the appropriate choice of the relaxation time depends on the physical phenomenon of interest. 
If one is interested in kinetic equilibration, the relevant relaxation time is determined by the damping time of the heavy quarks. 
In our case, we are interested in the dissociation of quarkonium induced by decoherence or excitation of the bound state, and therefore take the decoherence time as the relevant relaxation time.

When $E\lesssim m_D$, the quarkonium motion is slow compared with the characteristic dynamics of soft medium degrees of freedom with energy $\sim m_D$, so that the quarkonium can be regarded as almost frozen from their perspective.
This observation justifies evaluating the decoherence rate using the collision rate $\Gamma(r)$ of a static color-singlet dipole of size $r$.
In the weakly coupled regime and assuming $r\sim r_D$, the collision rate $\Gamma(r)$ was computed in \cite{Laine:2006ns} and is given in Sec.~\ref{sec:typical_medium_eff}.
The $r$ dependence of the collision rate arises from the interference between the amplitudes of the heavy quark and antiquark.
Since $\Gamma(r)\sim g^2 T$ for $r\sim r_D$ and saturates at longer distance, the decoherence time scale is $\tau_R \sim 1/g^2 T$ for $r\gtrsim r_D$.
For smaller dipole $r\ll r_D$, the interference between the amplitudes of the quark and antiquark suppresses their interaction with the gluons. 
Consequently, the collision rate is suppressed as $\Gamma(r)\sim g^2T (m_Dr)^2\ln(1/m_Dr)$ for $1/T \ll r\ll r_D$,
where the lower bound on $r$ reflects the validity of the HTL approximation.
For even smaller dipoles $r\ll 1/T$, multipole expansion becomes applicable, allowing thermal effects to be systematically incorporated.
At the leading-order expansion, the collision rate scales as $\Gamma(r)\sim g^2 T m_D^2 r^2$.
In summary, neglecting logarithmic corrections
\begin{align}
    \tau_{R}\sim\left\{\begin{aligned}
        &\frac{1}{g^2T} && (E\lesssim m_D, \quad r\gtrsim r_D)\\
        &\frac{1}{g^4T^3r^2} && (E\lesssim m_D, \quad r\ll r_D)\\
    \end{aligned}\right. .
\end{align}

When $E\gtrsim T\gg m_D$ and the multipole expansion is applicable $r\ll 1/T$, the decoherence of quarkonium is most efficiently induced by the absorption of a real gluon (\cite{Bhanot:1979vb, Brambilla:2011sg}), a process known as gluo-dissociation.
The corresponding rate is estimated as $\Gamma(r)\sim g^2 TE^2 r^2$, which gives the decoherence time scale
\begin{align}
    \tau_{R}\sim \frac{1}{g^2 TE^2r^2} \quad (E\gtrsim T \gg m_D, \quad r \ll 1/T).
\end{align}
Similarly, when $m_D\ll E\ll T$ and $r\ll 1/T$, the decoherence is again most effectively induced by the absorption of a real gluon (\cite{Brambilla:2013dpa}), with a rate $\Gamma(r)\sim g^2 E^3 r^2$.
However, the hierarchy of scales $m_D\ll E\ll T$ is realized only in the strict weak-coupling regime $g\ll 1$, and we therefore do not discuss this case further.

\subsubsection{Regimes of quarkonium in the medium}
\begin{figure}
\begin{center}
\includegraphics[width=0.44\textwidth]{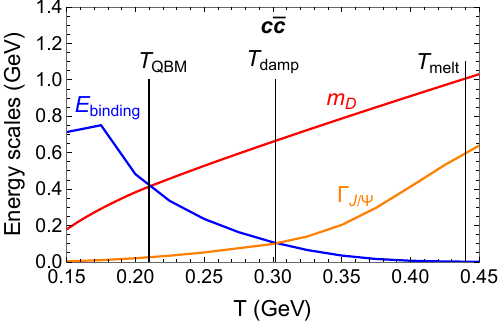}
\includegraphics[width=0.44\textwidth]{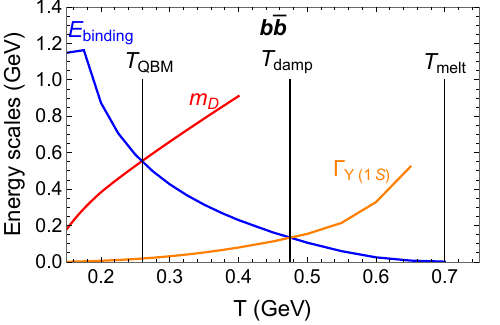}
\vspace{0cm}
\caption{ 
Three energy scales of quarkonium in the QGP, the binding energy $E_{\rm binding}$, the Debye mass $m_D$, and the decay width $\Gamma$, are plotted as functions of temperature.
Quantum Brownian regime is realized above $T_{\rm QBM}$ and quantum optical regime is realized below $T_{\rm QBM}$.
Rotating wave approximation is applicable below $T_{\rm damp}$.
Reproduced from \cite{Delorme:2024rdo}. The calculations presented here are in a one-dimensional setting, using a complex potential whose parameters are adjusted so that the numbers that come out are of the same order of magnitude as those one would obtain in a three-dimensional setting.}
\label{fig:regimes}
\end{center}
\end{figure}

As we have seen, the regime of quarkonium in the QGP is complicated by the fact that both $\tau_{\rm pl}$ and $\tau_R$ depend on the dipole size $r$. 
As the binding energy $E_{\rm binding}$ changes, the size of the bound state also changes, thereby modifying these time scales.
Their dependence on the coupling $g$ further complicates the situation.
To illustrate how the regime is determined, let us consider a simple model based on a complex potential (\cite{Delorme:2024rdo}). 
Fig.~\ref{fig:regimes} shows three characteristic energy scales as functions of temperature: the binding energy $E_{\rm binding}$, the Debye mass $m_D$, and the decay width $\Gamma$. 
Identifying the characteristic time scales as $\tau_Q\sim 1/E_{\rm binding}$, $\tau_{\rm pl}\sim 1/m_D$, and $\tau_R\sim 1/\Gamma$, we can distinguish the following temperature regions.
\begin{itemize}
\item Markov approximation: At all temperatures, $\tau_R\gg\tau_{\rm pl}$, indicating that the Markov approximation is valid.

\item Above $T_{\rm melt}$: 
No bound state exists, so that $E_{\rm binding}=0$, or equivalently $\tau_Q\to\infty$.
The system is therefore in the quantum Brownian regime. 
Physically, the quarkonium state is no longer formed, and the heavy quark and antiquark diffuse essentially independently, interacting only through a potential that is too weak to support a bound state.

\item At $T=T_{\rm damp}$:
The binding energy becomes comparable to the decay width, $E_{\rm binding}\sim\Gamma$.
Above this temperature, the spectral function no longer exhibits a well-defined bound state peak, whereas below it, a distinct peak with a finite width remains.
Accordingly, the rotating wave approximation is applicable for $T\ll T_{\rm damp}$, even though the system can still be in the quantum Brownian regime.

\item At $T=T_{\rm QBM}$:
The binding energy becomes comparable to the Debye mass, $E_{\rm binding}\sim m_D$. 
Above this temperature, the quarkonium evolves more slowly than the soft medium degrees of freedom, $\tau_Q\gg\tau_{\rm pl}$, and the system is in the quantum Brownian regime. 
Below this temperature, the quarkonium evolves faster than the medium degrees of freedom, $\tau_Q\ll\tau_{\rm pl}$, corresponding to the quantum optical regime. 
In the latter regime, it is more convenient to describe the dynamics in terms of bound states rather than the phase space evolution of the heavy quark pair.
\end{itemize}

\ \\
\indent
In Table \ref{tab:quarkonium_regimes}, we compare the time scales estimated in the previous section and present examples of the quantum Brownian and quantum optical regimes.
When the hierarchy $E\ll m_D\ll T$ is satisfied, quarkonium is in the quantum Brownian regime, characterized by $\tau_Q\sim 1/E\gg\tau_{\rm pl}$, since the medium correlation time is given by $\tau_{\rm pl}\sim 1/m_D$ or $1/T$.
To be more specific, let us consider two cases for different quarkonium sizes. 
For a large quarkonium with $r\sim r_D$, the relaxation time is estimated as $\tau_R\sim 1/g^2T$, which is longer than the medium correlation time $\tau_{\rm pl}\sim 1/m_D$.
In contrast, for a small quarkonium with $r\ll 1/T$, we have $\tau_R\sim 1/g^4T^3r^2$, which is longer than $\tau_{\rm pl}\sim 1/T$. 
Thus, in both cases, the Markov approximation, $\tau_R\gg\tau_{\rm pl}$, is justified.
It is worth noting that the hierarchy in the former case requires weak coupling, $g\ll 1$, whereas that in the latter case can be satisfied even for $g\sim 1$.

When the hierarchy $E\sim T\gg m_D$ holds, the quantum optical regime, characterized by $\tau_Q\sim 1/E\lesssim\tau_{\rm pl}$, is realized because the medium correlation time is given by $\tau_{\rm pl}\sim 1/T$ or $1/m_D$.
To be more specific, let us consider the small-dipole limit $r\ll 1/T$. 
In this case, the relaxation time is estimated as $\tau_R\sim 1/(g^2TE^2r^2)$, which is longer than the medium correlation time $\tau_{\rm pl}\sim 1/T$. 
Therefore, the Markov approximation is justified.

Therefore, we have identified two cases of the quantum Brownian regime and one case of the quantum optical regime, which are summarized as follows.
\begin{itemize}
    \item $E\ll m_D\sim 1/r\ll T$:
    The quarkonium is spatially extended, and thermal screening significantly modifies the potential between the heavy quark and antiquark.
    An appropriate effective description is provided by non-relativistic QCD (NRQCD).
    The corresponding master equation is discussed in Sec.~\ref{sec:master_NRQCD}.

    \item $E\ll m_D\ll T\ll 1/r$:
    The quarkonium is a small dipole, and thermal effects do not significantly modify the potential between the heavy quark and antiquark.
    Instead, the medium interacts with the quarkonium through its color dipole moment.
    An appropriate effective description is provided by potential non-relativistic QCD (pNRQCD).
    The corresponding master equation is discussed in Sec.~\ref{sec:master_pNRQCD}

    \item $m_D\ll E\sim T\ll 1/r$:
    The quarkonium is a small dipole, and the absorption of thermal gluons is the dominant mechanism for the dissociation of the heavy-quark bound state.
    An appropriate effective description is provided by potential non-relativistic QCD (pNRQCD).
    The corresponding master equation takes the form of a Boltzmann equation and is discussed in Sec.~\ref{sec:boltzmann_quarkonia}.
\end{itemize}
The effective field theories for quarkonium, NRQCD and pNRQCD, will be discussed in the next section.

\begin{table}[t]
    \centering
    \begin{tabular}{l|l|l|c}
    \hline
     & \hspace{1.5cm} Time scales & \hspace{1cm} Regime & Effective field theory \\ \hline
    (i) $T \gg m_D \sim 1/r \gg E$ &  $\tau_Q \sim 1/E$ \quad $\tau_{\rm pl}\sim 1/m_D$ \quad $\tau_{R} \sim 1/g^2T$ & Quantum Brownian regime & NRQCD \\
    (ii) $1/r\gg T \gg m_D \gg E$ & $\tau_Q \sim 1/E$ \quad $\tau_{\rm pl}\sim 1/T$ \quad \hspace{0.1cm} $\tau_{R} \sim 1/g^4T^3r^2$ &  Quantum Brownian regime & pNRQCD \\
    (iii) $1/r\gg E \sim T\gg m_D$ & $\tau_Q \sim 1/E$ \quad $\tau_{\rm pl}\sim 1/T$ \quad \hspace{0.1cm} $\tau_{R} \sim 1/g^2TE^2r^2$ & Quantum optical regime & pNRQCD \\
    \hline
    \end{tabular}
    \caption{Characteristic time scales, regimes in the open quantum systems, and corresponding effective field theories for quarkonium in a thermal medium.}
    \label{tab:quarkonium_regimes}
\end{table}

\subsection{Effective field theories for quarkonium in medium}\label{sec:EFT}
\subsubsection{Color degrees of freedom}
\label{sec-color}
An important feature of heavy quarkonium is that its constituents carry color charge. A heavy quark-antiquark pair can be arranged in either a color singlet or a color octet configuration. A quarkonium state must be a superposition of color singlet states and color octet states dressed with gluons to form a globally color neutral state. However, if $1/r\gg \Lambda_{QCD}$ we expect the color singlet to be the dominant component. Gluons with momentum larger than $1/r$ are weakly-coupled while those with momenta smaller than $1/r$ see quarkonium as a small color dipole.

Let us now summarize some key properties of the color singlet and color octet states.
\begin{itemize}
    \item \textit{Singlets:} The interaction between a heavy quark-antiquark pair in a color singlet configuration is attractive. Moreover, as we discussed before, if the radius is very small the medium can not resolve the internal structure of the bound state and sees quarkonium as a small color dipole. In this case, the interaction between the medium and quarkonium is weak even if the medium is strongly coupled. This is the basis of the color transparency phenomenon. The interaction rate is suppressed by a factor of $r^2$.
    \item \textit{Octets:} The interaction between a heavy quark-antiquark pair in a color octet configuration is repulsive, at least at small distances. This implies that, to first approximation, the octet configuration can not support bound states\footnote{An exception to this are quarkonium exotic states. However, these exotic states are expected to melt at relatively low temperatures. Exotic quarkonium states in heavy-ion collisions is also an active topic of research that is beyond the scope of this review.}. This implies that a transition from a singlet to an octet configuration is a dissociation process. Contrary to the singlet case, the octet has a global color charge. Therefore, in the $r\to 0$ limit the medium interacts with the octet as if it were a \textit{heavy gluon}. The interaction between the medium and the octet is not suppressed by any prefactor even when the radius is small. However, it can be encoded in a time-like Wilson line. Indeed, in pNRQCD the octet kinetic term is $\mathrm{Tr}(O^\dagger iD_0O)$ where $D_0$ is the covariant derivative. The field redefinition $O(t)=W(t,-\infty)\tilde{O}(t)$ (where $W$ is an adjoin Wilson line) transforms the covariant derivative into simple derivative.
\end{itemize}

Now, a clarification is in order. When we talk about singlets and octets in pNRQCD, we are referring to slightly different objects than in other contexts. In pNRQCD, singlets and octets are fields of the EFT that transform globally as singlets and octets under color rotations. They are related with NRQCD fields through the use of interpolating fields, fields made of heavy quark-antiquark pairs dressed with gluons such that they transform globally as singlets or octets. More specifically, the singlet is gauge invariant while the octet transforms as an adjoint source at the center-of-mass position $\mathbf{R}$. This is achieved by the use of Wilson lines. At leading order in perturbation theory, these Wilson lines can be safely ignored. However, they are important in non-perturbative regimes. In particular, they are crucial to make contact with lattice QCD computations.

Color structure has a crucial influence on the energy gap of the system. Let us compare what happens to a heavy electron hit by a thermal photon with the case of heavy quarkonium hit by a thermal gluon. The typical tri-momentum, $p$, of a heavy particle in a medium is of order $\sqrt{MT}$. This means that if we leave a test heavy particle in a medium and we wait enough time, it will acquire a momentum of this size, which corresponds to a kinetic energy of order $T$. In contrast, the typical tri-momentum of a medium particle is of order $T$. In the QED case, when the heavy electron is hit by a photon, the kinetic energy changes only by an amount of order $T\sqrt{T/M}$ while the potential energy does not change at all since the position is not instantaneously affected by the interaction. In the QCD case, when a heavy quark-antiquark pair in a singlet configuration is hit by a gluon, the kinetic energy changes analogously to the QED case. However, the potential energy switches sign in a singlet-octet transition. This implies that the energy gap between the initial and final states is of order $\alpha/r$. When deriving the master equation, the relevant energy scale is not the binding energy but the energy gap between the initial and final states. Due to the color dynamics discussed in this paragraph, the region of validity of the quantum Brownian regime is expected to be narrower in QCD that in the analogous QED case just because every time a singlet-octet transition occurs, it appears an energy gap that can only be ignored if $\alpha/Tr \ll 1$. 
The appearance of this energy gap makes the color transitions between the singlet and octet states inherently quantum in nature.
This, in turn, poses a fundamental obstacle to deriving the classical limit in QCD.

\subsubsection{Non-relativistic effective field theories for quarkonium}
Heavy quarkonium is a non-relativistic system. This implies a large separation of energy scales, precisely the situation in which EFTs are useful. In heavy-ion collisions, we are interested in the case $M\gg T$. Therefore, we can use an EFT called NRQCD in which degrees of freedom with energies of order $M$ are integrated out. Instead of having a QCD bispinorial field for the heavy quarks, we have two spinorial fields in NRQCD: one for the heavy quark and another for the heavy antiquark. The NRQCD Hamiltonian is the starting point of many computations in the open quantum system framework and it is also the starting point of pNRQCD. At leading order and in the Coulomb gauge, the NRQCD Hamiltonian reads
\begin{equation}
    H=H_Q+H_{\rm pl}+H_1\,.
\end{equation}
$H_Q$ is the system Hamiltonian
\begin{equation}
    H_Q=\frac{p^2}{M}+V_{s,o}\,,
\end{equation}
where the potential $V_{s,o}$ is either the singlet or octet potential in vacuum. $H_{\rm pl}$ is the medium Hamiltonian and $H_1$ is the interaction Hamiltonian
\begin{equation}    H_1=g\int\,d^3x\,A_0^a(\mathbf{x})n^a(\mathbf{x})\,,
\end{equation} 
where $n^a$ is the sum of the color charge densities of heavy quarks and antiquarks. This Hamiltonian ignores magnetic interactions, which are suppressed by powers of $1/M$. 

In the case $1/r\gg T$, we can integrate out the scale $1/r$ and obtain pNRQCD. In this EFT, the degrees of freedom are singlet and octet fields, which are coupled to low energy gluons and light quarks. The pNRQCD action reads
\begin{equation}
    S=\int\,dt\,d^3R\mathcal{L}_{pNRQCD}(t,\mathbf{R})\,.
\end{equation}
\begin{equation}
    \mathcal{L}_{pNRQCD}=\int d^3r\,\text{Tr}\left\{S^\dagger\left(i\partial_0-H_s\right)S+O^\dagger\left(iD_0-H_o\right)O\right\}+\mathcal{L}_{light}+\mathcal{L}_{int}\,,
\end{equation}
where $S(t,\mathbf{r},\mathbf{R})$ and $O(t,\mathbf{r},\mathbf{R})$ are the singlet and octet fields, respectively. $\mathcal{L}_{light}$ is the Lagrangian of low energy gluons and light quarks. Finally, $\mathcal{L}_{int}$ is the interaction Lagrangian between singlet and octet fields and low energy gluons.  Note that the leading order Lagrangian equation of motion of the singlet is the Schrödinger equation.  At leading order in the multipole expansion, it reads
\begin{equation}
    \mathcal{L}_{int}=g\int d^3r\,\text{Tr}\left\{O^\dagger\mathbf{r}\cdot\mathbf{E}S+S^\dagger\mathbf{r}\cdot\mathbf{E}O\right\}+g\int d^3r\,\text{Tr}\left\{O^\dagger\mathbf{r}\cdot\mathbf{E}O\right\}\,,    
\end{equation}
where $\mathbf{E}$ is the chromoelectric field. 

Several remarks are in order
\begin{itemize}
    \item $r$ is not a dynamical variable in pNRQCD, it has to be regarded as a label over which we integrate in the Hamiltonian. On the other hand, gauge fields are only sensitive to the center-of-mass coordinate $\mathbf{R}$ and not to the relative distance $\mathbf{r}$ due to the multipole expansion. In this way, the perturbative expansion in pNRQCD becomes a mixture of field theory and quantum mechanics perturbation theory.
    \item In the strict $r=0$ limit, the singlet does not interact with light fields at all while the octet interacts with them as if it were a heavy gluon. This is consistent with the color transparency phenomenon discussed before.
    \item At leading order in the multipole expansion, quarkonium only interacts with the chromoelectric field. Therefore, when we make the trace over the environment degrees of freedom, we will only encounter chromoelectric correlators. 
    \item A singlet that interacts with the medium transitions to an octet state. The octet has a \textit{trivial} medium interaction encoded in the covariant derivative. However, this interaction is just a color rotation that does not produce any change in a density matrix that is diagonal in color space. This interaction can be easily absorbed by performing a field redefinition or working in the temporal gauge. By means of dipole interactions with the chromoelectric field, the octet can transition either to a singlet or to another octet. But, the octet-octet transition is more likely to happen than the octet-singlet one. This is just a consequence of the counting of the number of degrees of freedom. There are 8 octet states and only 1 singlet state. The singlet-octet dynamics discussed here is already present in NRQCD and it is just a consequence of the non-Abelian algebra of the color group. However, in pNRQCD it is already visible at the Lagrangian level since the singlet and octet fields are explicit degrees of freedom.
\end{itemize}

\section{The quantum Brownian regime}
\label{sec:master_quarkonia}
Now we focus on the regime in which the temperature, and all other relevant medium induced energy scales, are much larger than the binding energy. In the language of open quantum systems, this means that $\tau_Q\gg\tau_{\rm pl}$ and, therefore, we are in the quantum Brownian regime. The physical interpretation is that the medium dynamics is so fast compared to the evolution of the heavy quarks that the medium interaction is seen as instantaneous from the point of view of quarkonium. We note that the hierarchy $m_D\gg E$ does not completely determine the temperature regime as we must also take into account the relation between $r$ and $r_D$. In the case $r\sim r_D$, we would use the NRQCD Hamiltonian to obtain the master equation. On the other hand, in the case $r\ll r_D$, it is more convenient to use the pNRQCD approach. Here, we will discuss in more detail the NRQCD based approach. However, most of the discussion can be easily translated to the pNRQCD case.

\subsection{Master equation for quarkonium in nonrelativistic QCD}
\label{sec:master_NRQCD}

The equations that we want to solve describe the time evolution of the density matrix of a $Q\bar Q$ pair in a quark-gluon plasma in equilibrium at temperature $T$. 
The reduced density matrix $\mathcal D$ is a matrix in color space, which we may conveniently decompose into singlet and octet components (\cite{Blaizot:2017ypk})
\beq\label{eq:DsDodef}
\mathcal{D} = \mathcal{D}_{\mathrm s}\left|\mathrm s\right>\left<\mathrm s\right| + \mathcal{D}_{\mathrm o}\sum_{i=1}^{N_c^2-1}\left|\mathrm o^{i}\right>\left<\mathrm o^{i}\right|,
\eeq
where $\left|\mathrm s\right>$ denotes a color singlet state and $\left|\mathrm o^{i}\right>$ a projection of a color octet state in the Hilbert space of the quark-antiquark pair. The equations satisfied by $\mathcal{D}_{\mathrm s}$ and $\mathcal{D}_{\mathrm o}$ can be written in the form
\begin{equation}\label{eq:2.1}
    \frac{\rmd}{\rmd t}\begin{pmatrix}\mathcal{D}_{\mathrm s}\\\mathcal{D}_{\mathrm o}\end{pmatrix} = \mathcal{L}\begin{pmatrix}\mathcal{D}_{\mathrm s}\\\mathcal{D}_{\mathrm o}\end{pmatrix}.
\end{equation}
The Liouville operator $\mathcal{L} = \sum_{i=0}^4 \mathcal{L}_{i} $  is  a $2\times 2$ matrix in the space spanned by $\mathcal{D}_{\mathrm s}$ and $\mathcal{D}_{\mathrm o}$. The expressions of  the  superoperators $\mathcal{L}_i$,  before color projection and center of mass elimination, are given by
\begin{align}
    &\mathcal{L}_{0}\mathcal{D} = - i\left[H_{Q},\mathcal{D}\right] \nonumber\\
    &\mathcal{L}_{1}\mathcal{D} = -\frac{i}{2}\int_{\r\r'}V(\r-\r')\left[n_{\r}^{a}n_{\r'}^{a},\mathcal{D}\right] \nonumber\\
    &\mathcal{L}_{2}\mathcal{D} = \frac{1}{2}\int_{\r\r'}W(\r-\r')\left(\left\{n_{\r}^{a}n_{\r'}^{a},\mathcal{D}\right\} - 2n_{\r}^{a}\mathcal{D}n_{\r'}^{a}\right) \nonumber\\
    & \mathcal{L}_{3}\mathcal{D} = -\frac{i}{4T}\int_{\r\r'}W(\r-\r')\left(\dot{n}_{\r}^{a}\mathcal{D}n_{\r'}^{a} - n_{\r}^{a}\mathcal{D}\dot{n}_{\r'}^{a} + \frac{1}{2} \left\{\mathcal{D},\left[\dot{n}_{\r}^{a},n_{\r'}^{a}\right]\right\}\right)\nn
    & \mathcal{L}_{4}\mathcal{D} = \frac{1}{32 T^2}\int_{\r\r'}W(\r-\r')\left(\{\dot{n}_{\r}^{a}\dot n_{\r'}^{a},\mathcal{D}\} -  2\dot n_{\r}^{a}\mathcal{D}\dot n_{\r'}^{a}\right).
   \label{eq:2.2} 
\end{align}
In these equations, $H_{Q}$ is the free quark Hamiltonian (i.e., the kinetic energy), $V$ and $W$ are respectively the real and imaginary parts of a complex potential, and $n_{\x}^{a}$ is the color charge density operator at location $\x$: 
\beq\label{colordensity}
n^a_{\x}=\delta(\x-\hat \r)\, t^a\otimes \mathbb{I} -\mathbb{I}\otimes\delta(\x-\hat \r) \, \tilde t^a,
\eeq
where $\hat \r$ is the position operator, and  the two components of the tensor product refer respectively to the Hilbert spaces of the heavy quark for the first component and the heavy antiquark for the second component. In Eq.~(\ref{colordensity}), $t^a$ is a color matrix in the fundamental representation of SU(3) and $\tilde t^a$ denotes its transpose. The matrix elements of the time derivative of $n_{\x}=\delta(\x-\hat \r)$  are given by \cite{Blaizot:2017ypk}
 \beq\label{divjx}
\bra{\r}\dot n_{\x}\ket{\r'}=-\frac{1}{2iM}\left\{\left[\bm\nabla_{\r} \delta(\r-\r')\right] \cdot\bm\nabla_{\x} [\delta(\x-\r')+\delta(\x-\r)]\right\}, 
\eeq
where $M$ is the mass of the heavy quark. Thus the presence of a time derivative of the density in Eqs.~(\ref{eq:2.2}) brings in a factor $1/M$ and two spatial derivatives in the final expressions of the corresponding coordinate space representation of the superoperators.

In Eqs.~(\ref{eq:2.2}) the operator $\mathcal{L}_{0}$ describes the free motion of the quarks (i.e. their kinetic energy), while the operator $\mathcal{L}_{1}$ describes the attractive or repulsive effects of the real potential $V$. Together, the operators $\mathcal{L}_{0}$ and $\mathcal{L}_{1}$ describe a unitary evolution of the $Q\bar Q$ system. In contrast, the other operators, which involve the imaginary potential $W$, imply a non-unitary evolution.  The operator $\mathcal{L}_{2}$ captures  the effect of the random kicks due to collisions of the heavy quarks with the plasma constituents which lead to diffusion in momentum space and collisional decoherence.  The operator $\mathcal{L}_{3}$, linear in the velocity, accounts for friction and dissipation. It produces a drag term that is responsible for the kinetic equilibration of the heavy quarks. This drag term becomes a leading contribution when the momentum is of order $\sqrt{MT}$, which is the typical momentum of a heavy particle in a medium. The operator $\mathcal{L}_{4}$ brings in corrections which are quadratic in the velocity and which guarantee the positivity of the evolution. It ensures that the equation has the form of a Lindbald equation.

The qualitative picture is the following. When a heavy quark-antiquark pair is introduced in the medium, they decohere quite fast both in color and position space. To see this, let us consider the static limit in which $M\to\infty$. This limit implies that we can ignore the kinetic term in the Hamiltonian and that $\dot n^a(\x)$ vanishes. In this case, we can see the right-hand side of the evolution vanishes if the density matrix is diagonal in color and position space. In the non-static limit this is still qualitative true as numerical simulations show (\cite{Daddi-Hammou:2025hdz}). The decoherence rate scales like $-W(\r-\r')$, which implies that the more non-diagonal the density matrix is in coordinate space, the faster it decoheres. It is interesting to also look at this process in momentum space. An almost diagonal density matrix implies a large momentum Wigner function. The relative momentum will increase until it reaches a point in which the drag term becomes as important as the decoherence term. At this point, a Langevin-like equation becomes an accurate description of the dynamics. A discussion of this semi-classical regime is given in Sec.~\ref{sec:semi-classical}. However, it is important to note that an exemption to this picture is the case in which $r$ is as small as $r-r'$. This is precisely a case that could have a significant contribution to bound states, where quantum nature is also relevant.

\subsubsection{Lindbladization of the quarkonium master equation}
To identify the microscopic processes underlying quarkonium evolution, it is useful to diagonalize the dissipator by performing a Fourier transform and to examine the resulting jump operators. 
We obtain
\begin{align}
    \frac{\rmd {\cal D}_Q(t)}{\rmd t}+i[H_Q, {\cal D}_Q]
    &\approx
    - \frac{i}{2}\int_{\q}V(\q)
    [n_{\q}^{a\dagger}n_{\q}^a,{\cal D}_Q]\nonumber \\
    &\quad
    + \int_{\q}[-W(\q)]\left(
    n_{\q}^a {\cal D}_Q n_{\q}^{a\dagger}
    -\frac{1}{2}n_{\q}^{a\dagger}n_{\q}^a{\cal D}_Q
    -\frac{1}{2}{\cal D}_Q n_{\q}^{a\dagger}n_{\q}^a
    \right)
    \nonumber\\
    &\quad
    +\frac{i}{4T}\int_{\q}[-W(\q)] \left(
    \dot n_{\q}^a {\cal D}_Q n_{\q}^{a\dagger}
    - n_{\q}^a {\cal D}_Q \dot n_{\q}^{a\dagger}
    - n_{\q}^{a\dagger}\dot n_{\q}^a {\cal D}_Q
    + {\cal D}_Q \dot n_{\q}^{a\dagger} n_{\q}^a 
    \right).
\end{align}
Although the equation truncated at this order is not in Lindblad form, it can be recast into Lindblad form by including subleading terms involving second-order derivatives, which are denoted by ${\cal L}_4$ (\cite{Blaizot:2017ypk,Akamatsu:2014qsa}).
The resulting jump operators and the corresponding correction to the system Hamiltonian are
\begin{align}
    \label{eq:jump_nrqcd}
    L_{\q}^a
    &= \sqrt{-W(\q)}
    \left(n_{\q}^a + \frac{i}{4T}\dot n_{\q}^a\right),\\
    \label{eq:delta_H_nrqcd}
    \Delta H_Q
    &= \frac{1}{2}\int_{\q}V(\q) n_{\q}^{a\dagger}n_{\q}^a
    - \frac{1}{8T}\int_{\q}W(\q)
    \left\{n_{\q}^a,\dot n_{\q}^a\right\}.
\end{align}
At leading order in the derivative expansion, the jump operator takes the explicit form
\begin{align}
    L_{\q}^a = \sqrt{-W(\q)}
    \left[
     e^{i\q\cdot\x_Q} t^a \otimes \mathbb{I}
    - \mathbb{I} \otimes e^{i\q\cdot\x_{\bar Q}} \tilde t^{a}
    \right].
\end{align}
This operator describes scattering of a heavy quark–antiquark pair off plasma constituents, with momentum transfer \(\q\) and color structure labeled by $a$. 
The scattering acts coherently on the heavy quark and antiquark, with a rate $-W(\q)>0$.
The derivative correction, proportional to \(i\dot n_{\q}^a\), can be expressed in terms of the commutator with the heavy-quark Hamiltonian as $\dot n_{\q}^a = i[H_Q,n_{\q}^a]$. 
It accounts for the energy difference between the heavy-quark states before and after a collision
and contributes as $E/T$ correction to the leading order terms.
This correction ensures that the resulting Lindblad equation approximately satisfies detailed balance (\cite{Akamatsu:2025xrl}).
The derivative correction is referred to as a recoil term because it accounts for the displacement of the heavy quark during a collision with the medium.

\subsubsection{Solving the master equation in nonrelativistic QCD}
\label{sec:solvingNRQCD}
The Lindblad equation (\ref{eq:Lindblad}) with the jump operators in Eq.~\eqref{eq:jump_nrqcd} and the Hamiltonian correction in Eq.~\eqref{eq:delta_H_nrqcd} is not the most convenient form for numerical simulations or for studying the dynamics of the color degrees of freedom.
In particular, it is sufficient to keep track of the diagonal  component in the color-octet sector, rather than its detailed distribution among the octet states. 
To this end, we trace over the internal color degrees of freedom within the singlet and octet sectors to define the corresponding reduced density operators, \({\cal D}_s\) and \({\cal D}_o\), respectively. 
We then write the density operator in block-diagonal form as
\begin{align}
    {\cal D}_Q =
    \begin{pmatrix}
        {\cal D}_s & 0 \\
        0 & {\cal D}_o
    \end{pmatrix}.
\end{align}
At leading order in the derivative expansion, that is, keeping only the operators ${\cal L}_i$ up to ${\cal L}_2$ in Eqs.~(\ref{eq:2.2}), the Lindblad equation governing the relative motion becomes
\begin{equation}
\label{eq:sinandcos}
    \frac{d\mathcal{D}_Q}{dt}
    = -i \left[H_Q', \mathcal{D}_Q \right]
    + \sum_{i=0}^2\int_{\q}
    \left(
    C_{\q}^i \mathcal{D}_Q C_{\q}^{i\dagger}
    - \frac{1}{2}
    \left\{ C_{\q}^{i\dagger} C_{\q}^i,
    \mathcal{D}_Q \right\}
    \right),
\end{equation}
where center-of-mass momentum of quarkonium is fixed to 0.
Here the color-dependent potentials are incorporated into the system Hamiltonian,
\begin{equation}
    H_Q'\equiv
    \begin{pmatrix}
        H_s & 0\\
        0 & H_o
    \end{pmatrix}
    \equiv
    \begin{pmatrix}
        \frac{p^2}{M}-C_F\displaystyle{\frac{\alpha_s}{r}e^{-m_Dr}} & 0\\
        0 & \frac{p^2}{M}+\displaystyle{\frac{1}{2N_c}\frac{\alpha_s}{r}e^{-m_Dr}}
    \end{pmatrix},
\end{equation}
and the jump operators can be classified into three types:
\begin{align}
    C_{\q}^0
    &\equiv
    \begin{pmatrix}
        0 & \frac{1}{\sqrt{2N_c}}L_{\q}\\
        \sqrt{C_F}L_{\q} & 0
    \end{pmatrix},\quad
    C_{\q}^{1}
    \equiv
    \sqrt{\frac{N_c^2-4}{4N_c}}
    \begin{pmatrix}
        0 & 0\\
        0 & L_{\q}
    \end{pmatrix},\quad
    C_{\q}^{2}
    \equiv
    \sqrt{\frac{N_c}{4}}
    \begin{pmatrix}
        0 & 0\\
        0 & \overline{L}_{\q}
    \end{pmatrix},
\end{align}
where
\begin{align}
    L_{\q}&\equiv
    2\sqrt{-W(\q)}
    \sin\left(\frac{\q\cdot\r}{2}\right),\quad
    \overline L_{\q}\equiv
    2\sqrt{-W(\q)}
    \cos\left(\frac{\q\cdot\r}{2}\right).
\end{align}
The jump operator \(C_{\q}^0\) describes transitions between the color-singlet and color-octet sectors, whereas \(C_{\q}^1\) and \(C_{\q}^2\) describe octet-to-octet scattering through two distinct color channels.
At next-to-leading order in the derivative expansion, both the Hamiltonian $H_Q'$ and the jump operators $C_{\q}^{i}$ receive corrections.
The resulting next-to-leading-order Lindblad master equation has been numerically investigated.

\cite{Miura:2022arv} and \cite{Delorme:2024rdo} performed numerical simulations of quantum master equations in one spatial dimension, describing the coupled evolution of the spatial and color degrees of freedom of a heavy quark-antiquark pair in a QGP.
In \cite{Miura:2022arv}, a nonlinear stochastic Schr\"odinger equation is solved for the wave functions of quarkonium $\ket{\psi^{(i)}(t)}$ in such a way that the density matrix is a solution to the Lindblad equation:
\begin{align}
    {\cal D}_Q(t) = \lim_{N\to\infty} \frac{1}{N}\sum_{i=1}^N \ket{\psi^{(i)}(t)}\bra{\psi^{(i)}(t)}.
\end{align}
This kind of numerical techniques of stochastically solving the Lindblad equation are referred to as stochastic unraveling and a particular method, ``quantum state diffusion" (\cite{Gisin:1992rxp}), was employed there.
In \cite{Delorme:2024rdo}, the master equation is solved for density matrix ${\cal D}_Q$ using the Crank-Nicolson scheme.
We also note that several numerical studies have also investigated the quarkonium master equation in the Abelian limit (\cite{Miura:2019ssi,Alund:2020ctu,Rais:2025gwb,Daddi-Hammou:2025hdz}).

\begin{figure}
\begin{center}
\includegraphics[width=0.44\textwidth]{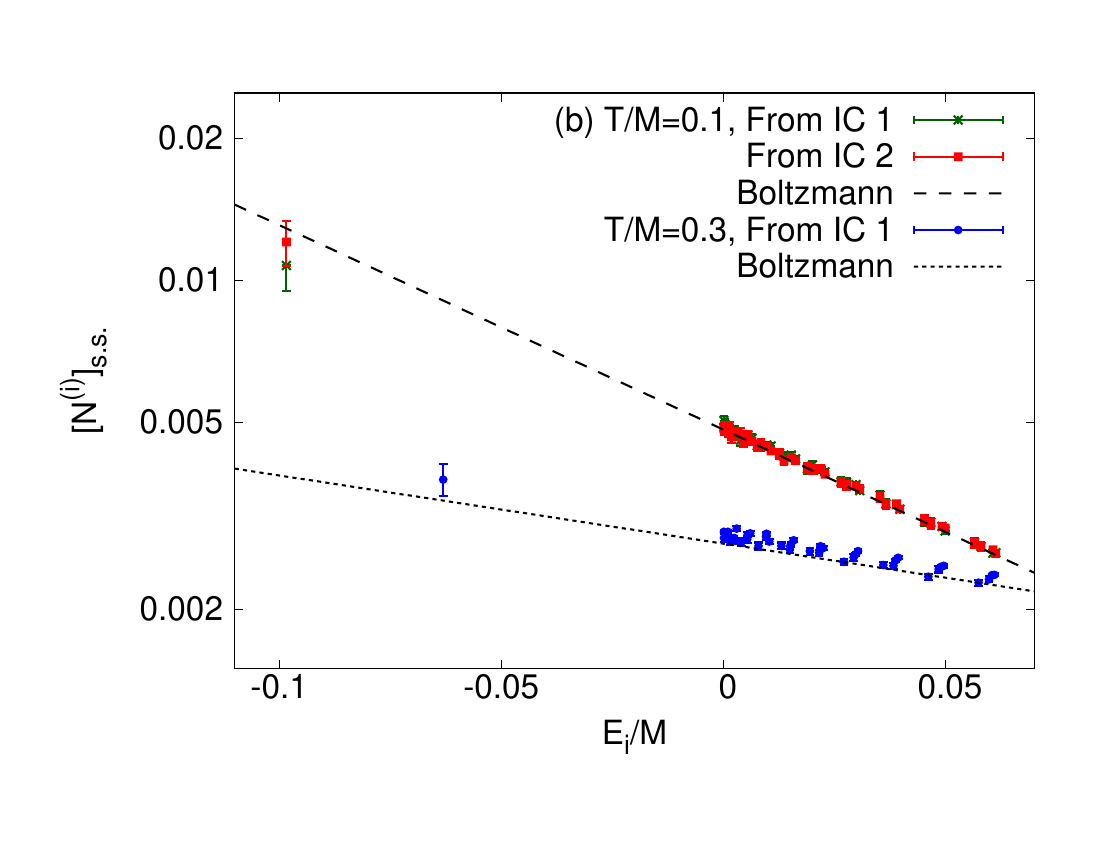}
\includegraphics[width=0.49\textwidth]{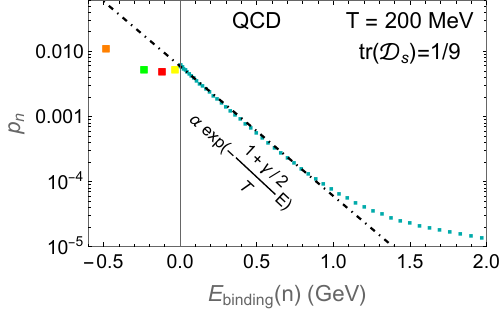}
\vspace{0cm}
\caption{ 
Distribution of in-medium eigenstates in the steady state.
Left panel (\cite{Miura:2022arv}): The distribution is consistent with the Boltzmann distribution within the statistical errors.
The ground state occupation slightly deviates from the Boltzmann distribution.
Right panel (\cite{Delorme:2024rdo}): The distribution of the unbound states is consistent with a modified Boltzmann distribution while the bound state occupations show significant deviation. 
The parameter $\gamma$ is calculated in \cite{Delorme:2024rdo} and involve the operator ${\cal L}_4$. 
Reproduced from \cite{Miura:2022arv} and \cite{Delorme:2024rdo}.}
\label{fig:steadystate_NRQCD}
\end{center}
\end{figure}

Below, we summarize some of the important findings from numerical studies of the quarkonium master equation:
\begin{itemize}
    \item Collisions with the medium rapidly suppress the off-diagonal components of the reduced density matrix in coordinate space mainly through the action of the operator ${\cal L}_2$, making coordinate space a preferred basis for describing the dynamics (Fig.~\ref{fig:decoherence_NRQCD}).
    Furthermore, color equilibration proceeds rapidly through continuum states but is significantly slower in the region occupied by bound states, where color-dipolar interactions are suppressed. 
    This suppression contributes to the enhanced survival probability of bound states (\cite{Delorme:2024rdo}).
    \item \cite{Miura:2022arv} demonstrated that the inclusion of heavy-quark recoil terms is essential for reproducing the Boltzmann distribution as the steady state of the system, including both color-singlet and color-octet channels, within the statistical uncertainties of stochastic simulations based on the quantum state diffusion method (Fig.~\ref{fig:steadystate_NRQCD}, left).
    The steady state is obtained from the density matrix evolved to sufficiently late times.
    \item \cite{Delorme:2024rdo} further investigated the steady state by solving the Liouvillian zero-mode equation, \({\cal L}{\cal D}^{ss}_Q=0\). They identified a systematic deviation of the steady state from the thermal state. The deviation is small, can be explicitly calculated and its origin can be attributed to the contribution of the operator ${\cal L}_4$ needed to obtain a Lindblad form of the master equation. Furthermore
    they found that the steady-state populations of the bound states deviate significantly from the corresponding Boltzmann weights at low temperatures (Fig.~\ref{fig:steadystate_NRQCD}, right).
    This deviation is proper to QCD and is not present in the equivalent QED calculation. Furthermore it disappears at high temperature suggesting a possible breakdown of the QBM approximation at the relatively low temperature where it appears.  Further studies would be needed to clarify this issue.
    \item Among the terms in the Liouville operator ${\cal L} = {\cal L}_0 + {\cal L}_1 + {\cal L}_2 + {\cal L}_3 + {\cal L}_4$, it is found that ${\cal L}_3$, which represents the recoil correction to the jump operator, not only plays an essential role for thermalization but also reduces the relaxation rate of bound states (\cite{Miura:2022arv,Delorme:2024rdo}). 
    In addition the term ${\cal L}_3$ counteracts the action of ${\cal L}_2$ in bringing the density matrix to the diagonal form: in the presence of ${\cal L}_3$, the off-diagonal matrix elements remain finite within a range of the order of the thermal wavelength.
    Furthermore, \cite{Delorme:2024rdo} investigated in detail the role of ${\cal L}_4$, which is required to cast the master equation into Lindblad form, in the evolution of the reduced density matrix.
    \item The validity of the dipole limit is investigated by comparing its results with those obtained from the full Lindblad equation in \cite{Miura:2022arv}. 
    They found that the dipole limit provides a quantitatively reliable description of the dynamics over a finite time interval relevant to relativistic heavy-ion collisions. 
    Importantly, the dipole limit substantially reduces the computational cost, making it a useful tool for numerical studies of quarkonium dynamics in the quark-gluon plasma.
    It is discussed in the next subestion.
\end{itemize}

\subsection{Quantum Brownian motian in the small dipole limit}
\label{sec:master_pNRQCD}
Now we are going to discuss the case $1/r\gg T,m_D\gg E$. Since $1/r\gg T,m_D$, we can use the $T=0$ pNRQCD Lagrangian as starting point. Because all thermal scales are larger than the binding energy, we are in the quantum Brownian motion regime. The Lindblad equation obtained in this regime is (\cite{Brambilla:2016wgg,Brambilla:2017zei})
\begin{equation}
    \frac{\partial\mathcal{D}}{\partial t}=-i[H,\mathcal{D}]+\sum_{n=0,1}\left(C_i^n\mathcal{D}{C_i^n}^\dagger-\frac{1}{2}\{{C_i^n}^\dagger C_i^n,\mathcal{D}\}\right)\,,
\end{equation}
where
\begin{equation}
    H=\begin{pmatrix}
    \frac{p^2}{M}-C_F\displaystyle{\frac{\alpha_s}{r}}+\frac{\gamma r^2}{2} & 0 \\
    0 & \frac{p^2}{M}+\displaystyle{\frac{1}{2N_c}}+\frac{\gamma r^2(N^2_c-2)}{4(N^2_c-1)}
    \end{pmatrix}
\end{equation}
\begin{equation}
    C_i^0=\sqrt{\frac{\kappa}{N_c^2-1}}r_i\begin{pmatrix}
        0 & 1\\
        \sqrt{N_c^2-1} & 0
    \end{pmatrix}\,,
\end{equation}
and 
\begin{equation}
    C_i^1=\sqrt{\frac{(N_c^2-4)\kappa}{2(N_c^2-1)}}r_i\begin{pmatrix}
        0 & 0\\
        0 & 1
    \end{pmatrix}\,.
\end{equation}
In this Lindblad equation, all the information needed about the medium is encoded in the parameters $\kappa$ and $\gamma$. Note that this Lindblad equation, for simplicity, only contains the leading terms in the $E/T$ expansion. This is an equivalent approximation to ignore the $\mathcal{L}_3$ term in the previous master equation. NLO $E/T$ corrections in the pNRQCD framework have been studied in \cite{Brambilla:2022ynh}.

It is interesting to discuss the relation between this Lindblad equation and the one in eq. (\ref{eq:sinandcos}) in the $r\to 0$ limit. In principle, we could obtain this limit with the following procedure:
\begin{itemize}
    \item Substitute $\sin\left(\frac{\mathbf{q}\mathbf{r}}{2}\right)\to\frac{\mathbf{q}\mathbf{r}}{2}$ and $\cos\left(\frac{\mathbf{q}\mathbf{r}}{2}\right)\to 1$.
    \item Integrate for all $q$.
\end{itemize}
However, a difficulty arised if one attempts to calculate $\int\frac{\,d^3q}{(2\pi)^3}q^2\Delta^<(0,q)$  in the HTL approximation.
The reason is the following, the HTL approximation takes into account only the effect of low energy modes of order $gT$. However, the more rare scattering with particles with energy of order $T$ happens to be a necessary contribution to compute $\kappa$. Another way to look at it is the following, we are comparing the master equations obtained assuming $1/r\gg T,m_D\gg E$ and $T\gg m_D\sim 1/r\gg E$. Obviously, these are not directly connected because the regime $1/r\sim T\gg m_D\gg E$ is found in the middle (\cite{Escobedo:2010tu}). A more elaborated discussion about the connection of the two master equations in the small radius limit can be found in \cite{Akamatsu:2020ypb}.

\begin{figure}
    \centering
    \includegraphics[width=0.5\linewidth]{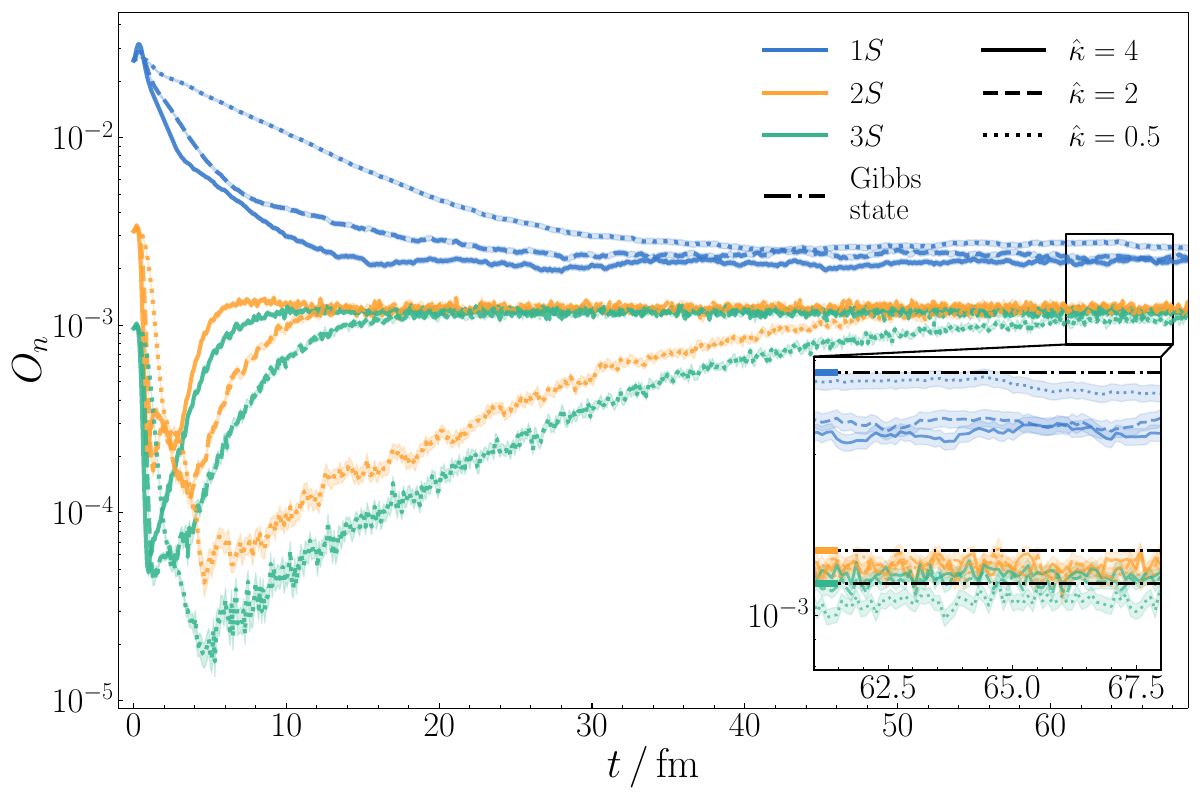}
    \caption{Time evolution of S-wave overlaps $O_n$ from a simulation of the pNRQCD master equation at NLO in $E/T$ at $T=450\,\textrm{MeV}$. Reproduced from \cite{Brambilla:2025sis}.}
    \label{fig:Gibbs_pNRQCD}
\end{figure}

Thermalization and classicality has been extensively studied in pNRQCD (\cite{Brambilla:2025sis,Brambilla:2026ivg}). See also (\cite{Delorme:2024rdo}) and (\cite{Daddi-Hammou:2025hdz}) for related studies in one-dimension.  The results are qualitatively similar to those reported in section \ref{sec:solvingNRQCD}, except for some notable differences that we are going to discuss in the following. The studies made in pNRQCD use the quantum trajectories method, discussed in the next subsection. This allows to compute the full three dimensional evolution. On the other hand, previously discussed works were done in one dimension. Some of the differences that we are going to mention are probably due to this and not by the use of a different master equation. 
\begin{itemize}
    \item As in NRQCD, the density matrix becomes almost diagonal in coordinate space as quarkonium evolves inside the medium. However, the surviving structure around $\mathbf{r}=\mathbf{0}$ observed in NRQCD is much less pronounced in the case of pNRQCD. This is probably due to the centrifugal force that appears for $l\neq 0$.
    \item The negativity of the Wigner distribution has been studied in pNRQCD. Although it is true that the thermal evolution largely suppresses negativity, there is a significant surviving negativity if we focus on $l=0$ states. States that have collided with the medium have typically a non-zero orbital angular momentum. Therefore, $l=0$ states are most likely surviving bound state whose wave function has some degree of negativity.
    \item The approach to the thermal Gibbs state is qualitatively similar to that observed in the master equation of section \ref{sec:solvingNRQCD}. Again, the larger deviations for the $\Upsilon(1S)$ state compare to excited states is due to the larger size of the $E/T$ corrections. This approach can be observed in Fig.~\ref{fig:Gibbs_pNRQCD}.
    \item It is important to note that not all observables are equally sensitive to the negativity of the Wigner density. Moreover, even if the thermal Wigner density were completely positive, we still need to take into account the negativity of the Wigner density of the bound state we need to project to in order to obtain the abundances. In \cite{Brambilla:2026ivg}, it was found that this effect was important for bottomonium excited states. 
\end{itemize}

\subsubsection{Quantum trajectory simulation for quarkonium}
Solving the Lindblad equation to obtain phenomenological predictions for quarkonium production in heavy-ion collisions is challenging due to the high dimensionality of the density matrix. Moreover, the medium found in a heavy-ion collision is not a static QGP brick. The temperature of the medium varies with time and position, and the properties of this temperature profile depend on the impact parameter of the collision. In practice, this means that to obtain the quarkonium yield for a given centrality class, one must solve the Lindblad equation for many different temperature profiles corresponding to different impact parameters, initial positions, and initial momenta of the quarkonium. In conclusion, to obtain phenomenological predictions we must be able to solve the Lindblad equation in a computationally efficient manner.

A solution to this problem is to use a so-called master equation unraveling, which allows one to solve the Lindblad equation by simulating the evolution of pure states instead of density matrices (\cite{Breuer:2007juk}). In this subsection, we are going to discuss the one that has been most widely used in quarkonium phenomenology, the quantum trajectory method (\cite{Dalibard:1992zz,Carmichael:1993xyz}). 
An alternative approach based on quantum computing and Stinespring dilation was proposed in \cite{Wei:2026iwq}.

Given a Lindblad equation with a Hamiltonian $H$ and a set of jump operators $\{L_i\}$, we can define the following operators:
\begin{itemize}
    \item For each jump operator $L_i$, we can define a partial decay operator $\Gamma_i = L_i^\dagger L_i$.
    \item We can define a total decay operator $\Gamma = \sum_i \Gamma_i$.
    \item We can also define an effective Hamiltonian $H_{\rm eff} = H - \frac{i}{2} \Gamma$.
\end{itemize}
The Lindblad equation can be rewritten in terms of these operators as
\begin{equation}
    \partial_t\mathcal{D}=-iH_{\rm eff}\mathcal{D}+i\mathcal{D}H_{\rm eff}^\dagger+\sum_i L_i\mathcal{D}L_i^\dagger.
\end{equation}
This equation represents the evolution with a non-Hermitian effective Hamiltonian $H_{\rm eff}$, which is interrupted by quantum jumps described by the jump operators $L_i$. The algorithm for the quantum trajectory method is as follows:
\begin{enumerate}
    \item Start with a pure state $\ket{\psi(t)}$ at time $t$.
    \item Generate a random number $r$ uniformly distributed in the interval $[0,1]$.
    \item If $r < \bra{\psi(t)}\Gamma\ket{\psi(t)}\Delta t$, then a quantum jump occurs. Choose a jump operator $L_i$ with probability $\bra{\psi(t)}\Gamma_i\ket{\psi(t)}/\bra{\psi(t)}\Gamma\ket{\psi(t)}$ and update the state as $\ket{\psi(t+\Delta t)} = L_i\ket{\psi(t)}$. Otherwise, evolve the state with the effective Hamiltonian as $\ket{\psi(t+\Delta t)} = e^{-iH_{\rm eff}\Delta t}\ket{\psi(t)}$.
    \item Normalize the state $\ket{\psi(t+\Delta t)}$.
    \item Repeat steps 2-4 for the desired number of time steps.
\end{enumerate}
It can be shown that the average over many quantum trajectories reproduces the evolution of the density matrix according to the Lindblad equation. This method has specific advantages for the case of quarkonium in heavy-ion collisions. Due to the symmetries of the problem, the effective Hamiltonian is diagonal by boxes such that it does not mix states with different angular momentum or color. This means that the more computationally expensive part of the evolution, which is the evolution with the effective Hamiltonian, can be done solving a one-dimensional Schr\"odinger equation for each box. The quantum jumps are relative rare events, and they are the only step in the evolution in which the state can change its angular momentum or color.

\begin{figure}
    \centering
    \includegraphics[width=0.5\linewidth]{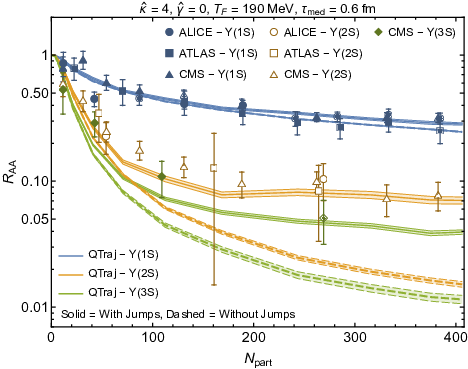}
    \caption{The nuclear suppression factor $R_{AA}$ of bottomonia states as a function of $N_{part}$. The solid and dashed lines indicate results obtained with and without quantum jumps, respectively. The experimental measurements shown are from the ALICE (\cite{ALICE:2020wwx}), ATLAS (\cite{ATLAS:2022exb}), and CMS (\cite{CMS:2018zza,CMS:2022rna}) Collaborations. Figure reproduced from (\cite{Brambilla:2023hkw})}
    \label{fig:Qtraj_results}
\end{figure}

The quantum trajectory method has been applied to quarkonium phenomenology in heavy-ion collisions in \cite{Brambilla:2020qwo,Brambilla:2021wkt}. The pNRQCD version of the Quantum Brownian motion regime was combined with the quantum trajectory method to simulate the evolution of quarkonium in a realistic hydrodynamic medium. The results were compared with experimental data for the nuclear modification factor $R_{AA}$ and the elliptic flow $v_2$ of bottomonium states in PbPb collisions at $\sqrt{s_{NN}}=5.02$ TeV, showing good agreement (see Fig. \ref{fig:Qtraj_results}). In the following, we summarize some interesting qualitative observations from these studies:
\begin{itemize}
    \item Not all observables are equally sensitive to quantum jumps. The yield of the ground state $\Upsilon(1S)$ is not very sensitive to quantum jumps, while the yields of excited states $\Upsilon(2S)$ and $\Upsilon(3S)$ are very sensitive to them. This is because wave-functions that do not jump tend to a stationary shape that corresponds to the eigenstate of the effective Hamiltonian with the smallest decay rate. $\Upsilon(1S)$ is dominated by these non-jumping trajectories, while $\Upsilon(2S)$ and $\Upsilon(3S)$ are dominated by jumping trajectories. Non-jumping trajectories can be simulated just solving the non-Hermitian evolution with the effective Hamiltonian, which is much simpler than simulating the full Lindblad equation.
    \item We can distinguish two types of recombination, that coming from correlated or uncorrelated sources. The master equations we have discussed only take into account correlated recombination. The reason is that they are derived assuming that the number of heavy particles in the medium is small. In the quantum trajectories method correlated recombination manifests in quantum jumps. Comparing the results of applying the quantum trajectories method with and without quantum jumps to experimental observables it has been established that correlated recombination is needed to reproduce excited states data (\cite{Brambilla:2021wkt}). A recent approach to include uncorrelated recombination in the open quantum system framework can be found in (\cite{Armesto:2025usb}).
\end{itemize}

\subsection{Quarkonium dissociation through non-Hermitian evolution with a complex potential}
\label{sec:Nonhermitian_evolution}

The key difference between Lindblad dynamics and non-Hermitian evolution is the presence of the jump term in the former, as discussed in Sec.~\ref{sec:master_eq}. 
In quarkonium evolution in the quantum Brownian regime, the jump operator induces transitions from a color-singlet bound state to a color-octet state. 
Once the system enters the octet sector, the probability of its returning to a singlet bound state is suppressed by a factor of approximately \(1/N_c^2\) under the democratic ansatz. 
Furthermore, even if $N_c$ is finite, a repulsive force acts between the heavy quark pair in the color-octet channel although suppressed by a factor $\propto 1/(N_c^2-1)$.
Therefore, in the large-\(N_c\) limit, quarkonium suppression is expected to be governed primarily by the loss rate of the singlet state due to quantum jumps, which is encoded in the imaginary part of the effective Hamiltonian.
In the quantum Brownian regime, the imaginary part of the effective Hamiltonian manifests itself as the imaginary part of the complex potential.

In a series of papers, \cite{Strickland:2011mw,Strickland:2011aa,Krouppa:2015yoa,Krouppa:2016jcl,Krouppa:2017jlg}, the authors solved the non-Hermitian evolution equation using the adiabatic approximation. 
As quarkonium propagates through a medium with a space-time-dependent temperature profile provided by a hydrodynamic model, its state is assumed to follow an instantaneous eigenstate of the effective Hamiltonian $H_{\rm eff}(t)$ adiabatically. 
The imaginary part of the corresponding complex energy $E_n(t)$ determines the decay rate, whose time integral governs the quarkonium survival probability.
However, the validity of the adiabatic approximation is not guaranteed, particularly when the energy gaps between excited states are small. 
In \cite{Boyd:2019arx}, the authors numerically solved the non-Hermitian evolution equation without invoking this approximation and compared the resulting state populations with the adiabatic estimates. 
The deviations were found to be only a few percent for the ground state $\Upsilon(1S)$, but reached 18\% for $\Upsilon(2S)$ and 36\% for $J/\psi$. 
These results indicate that nonadiabatic effects can be significant for excited quarkonium states.

\begin{figure}[h]
\begin{center}
\includegraphics[width=0.49\textwidth]{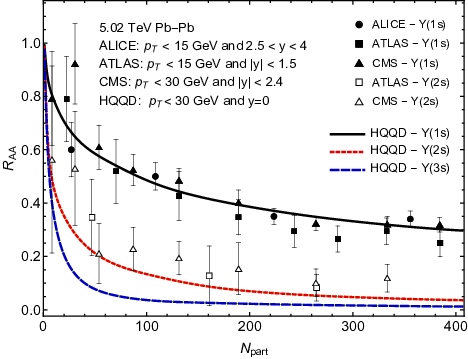}
\vspace{0cm}
\caption{Nuclear modification factor $R_{AA}$ for $\Upsilon(nS)$ as a function of centrality in PbPb collisions at $\sqrt{s_{NN}}=5.02$ TeV. 
The results of the complex-potential calculation are compared with experimental data from the ALICE, ATLAS, and CMS Collaborations. 
Reproduced from \cite{Islam:2020gdv}.}
\label{fig:complex_potential}
\end{center}
\end{figure}

In \cite{Islam:2020gdv,Islam:2020bnp}, the authors applied non-Hermitian evolution with a complex potential to bottomonium production in heavy-ion collisions. 
The effective Hamiltonian is given by
\begin{align}
    H_{\rm eff}=\frac{\p_{\rm rel}^{2}}{M}
    +V_{\rm Re}(r;T)+iV_{\rm Im}(r;T),   
\end{align}
where $V_{\rm Re}$ is a Karsch–Mehr–Satz potential and $V_{\rm Im}$ describes the thermal width associated with Landau damping. 
Starting from an initial wave packet for the heavy-quark pair, the authors numerically evolved the wave function and extracted the quarkonium yields by projecting onto the vacuum bound states. 
The resulting suppression was compared with experimental measurements, illustrating how the complex-potential approach can be applied to quarkonium phenomenology (Fig.~\ref{fig:complex_potential}).

Several remarks are in order regarding the limitations of the complex-potential approach.

\begin{itemize}
\item Non-Hermitian evolution alone does not describe the regeneration of quarkonium from unbound heavy-quark pairs. 
The importance of the jump terms omitted in the non-Hermitian evolution has been investigated in the Abelian case in \cite{Kajimoto:2017rel} and for $N_c=3$ in \cite{Miura:2022arv}. 
In these studies, the effects of the jump terms are incorporated through a noise term. In particular, the latter study found that including these terms has only a small effect on the survival probability of the bottomonium ground state, consistent with the suppression factor $1/N_c^2=1/9$. 
Similar comparisons were performed in \cite{Sharma:2019xum} and in \cite{Brambilla:2020qwo,Brambilla:2021wkt,Brambilla:2022ynh,Brambilla:2023hkw} in the dipole limit. 
These studies found that the effects of the jump terms are minor for the ground state but somewhat more significant for excited states.

\item The validity of the instantaneous approximation underlying the complex potential should be reconsidered when the binding energy $|E|$ is not much smaller than the medium temperature $T$, since higher-order corrections in $E/T$ may become important in the imaginary part of the potential. 
Physically, these corrections account for the recoil of heavy quarks during collisions with medium constituents. 
Including these corrections up to next-to-leading order tends to reduce the decay rate of the bound state (\cite{Miura:2022arv}). 
A similar trend was also found in the dipole limit in \cite{Brambilla:2022ynh}. 
More recently, the effects of retaining the full dependence on $E/T$ were analyzed in \cite{BR:2025lhx}. 
The results were found to be in qualitative agreement with the next-to-leading-order corrections, although the deviations become larger at lower temperatures.

\item Non-Hermitian evolution alone cannot describe the population of color-singlet states at late times when the initial heavy-quark pair is in a color-octet state, because transitions between the singlet and octet sectors are mediated by the jump terms. 
The importance of octet-to-singlet transitions depends on the initial color-octet fraction, which remains poorly constrained.
\end{itemize}

\subsection{Semi-classical approximation}
\label{sec:semi-classical}

The semi-classical approximation, when it is applicable, provides a simple description of the dynamics of heavy quarks in a QGP. It is at the root of many phenomenological approaches, and it is therefore important to understand its validity. The open quantum system approach sheds light on this issue, since this approximation follows naturally from the basic master equations that have been discussed so far.

\begin{figure}
\begin{center}
\includegraphics[width=0.95\textwidth]{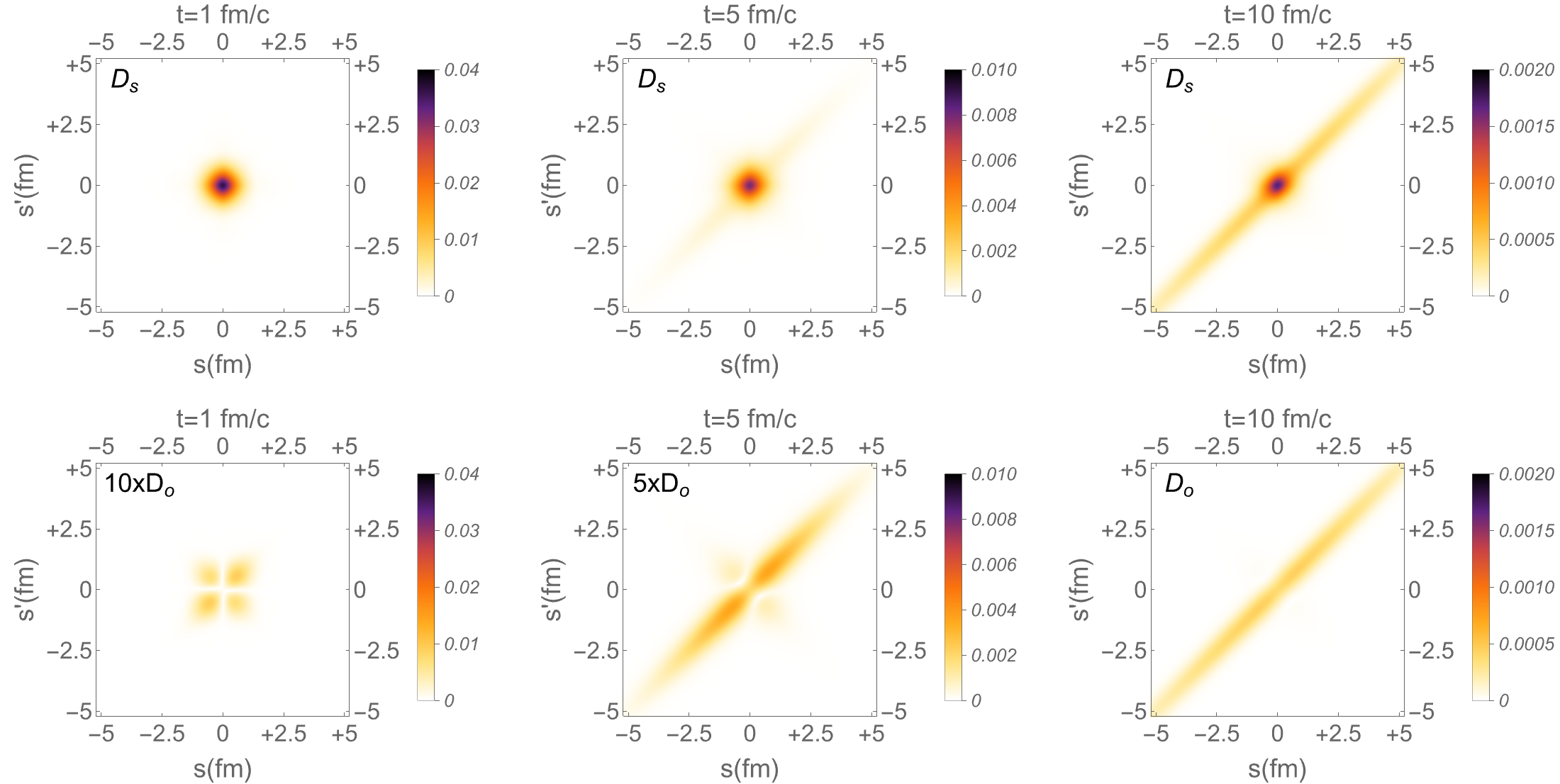}
\caption{ 
Time evolution of the singlet density matrix $\bra{s}{\cal D}_s(t)\ket{s'}$ and the octet density matrix $\bra{s}{\cal D}_o(t)\ket{s'}$ in a medium at temperature $T = 300$ MeV.
The initial state is an ``in-medium" 1S color singlet. The width along the diagonal is of the order of the thermal wavelength. Near the origin $s\sim s'$ the trace of the bound remains clearly visible. 
Reproduced from \cite{Delorme:2024rdo}.
A similar analysis of decoherence in the density matrix can be found in \cite{Miura:2022arv}.}
\label{fig:decoherence_NRQCD}
\end{center}
\end{figure}

The semi-classical approximation exploits the fact that the mass of  the heavy quark is large, i.e., $M\gg T$.  Thus, when the heavy quark is not too far from thermal equilibrium, its thermal wavelength $\lambda_{\rm th}\sim 1/\sqrt{MT}$ is small compared to the typical microscopic length scale $\sim 1/T$. Under such condition, the density matrix can be considered as nearly diagonal (in position space -- see Fig.~\ref{fig:decoherence_NRQCD} for an illustration). This can be deduced for instance from the equation of motion for the reduced density matrix of a single heavy quarks: 
\beq
\del_t\bra{r}{\cal D}\ket{r'}=\cdots -\Gamma(\r-\r')\bra{r}{\cal D}\ket{r'},
\eeq
where the factor $\Gamma(\r-\r')$ is the collision rate identified earlier, and we have written only that part of the equation where this is involved. Clearly $\Gamma$ produces a damping of the non diagonal elements (which actually vanishes near the diagonal, for reasons discussed above). Physically, this damping can be interpreted as an effect of decoherence induced by the collisions of the heavy quark with the plasma particles. 
Because of this phenomenon, the density matrix becomes nearly diagonal: $\bra{r}{\cal D}\ket{r'}\simeq 0$ when $|\r-\r'|\gtrsim \lambda_{th}$,  motivating a semi-classical approximation. In this case this consists in an expansion in $|\r-\r'|$, which  yields Fokker-Planck and  associated Langevin equations (\cite{Blaizot:2015hya, Blaizot:2017ypk}).

To see how these equations emerge from a master equation, let us focus for simplicity on the case of a single heavy quark, and take the Wigner transform of Eq.~(\ref{eq:2.2})  with respect to $\y=\r-\r'$. 
 We define, with a slight abuse of notation, and ${\cal R}=(\r+\r')/2$, 
\beq
{\cal D} ({\cal R},\p,t)=\int \rmd^3\y \,\rme^{-i\p\cdot\y}\, {\cal D} ({\cal R},\y,t),
\eeq
and obtain
\beq
\label{eqforrhoQEDM4W}
{\cal L}=  -\frac{\p}{M} \cdot \nabla_{\cal R} +\frac{1}{2} \nabla_\p\cdot {\cal H}(0) \cdot \nabla_\p 
+\frac{1}{2MT}\nabla_\p \cdot {\cal H}(0) \cdot\p .
\eeq
The corresponding equation for ${\cal D} ({\cal R},\p,t)$ may be interpreted as a Fokker-Planck equation. The second term in Eq.~(\ref{eqforrhoQEDM4W}), proportional to $\nabla_\p^2$ can be viewed as a diffusion term (in momentum space), and is associated with a noise term  in the corresponding Langevin equation (see below). It originates from the contribution ${\cal L}_2$. The last term, stemming from the operator ${\cal L}_3$, can be associated with friction.  This can be made more transparent by introducing the following definitions
\beq\label{noisedef}
{\cal H}_{ij}(0)=\frac{1}{3} \nabla^2 W(0)\,\delta_{ij}\equiv \eta\,\delta_{ij},\qquad \eta=2\gamma T.
\eeq
Then we operator above yields the following Fokker-Planck equation 
\beq
\left( \frac{\del}{\del  t}+\v\cdot\nabla_{\cal R}   \right)
  {\cal D} ({\cal R},\p,t)=\frac{1}{2}\eta \,\nabla_\p^2{\cal D} ({\cal R},\p,t)+\gamma \,\nabla_\p\cdot \left(\v \, {\cal D} ({\cal R},\p,t) \right), 
\eeq 
where $\v\equiv\p/M$  is the velocity of the particle. 
It is easily shown that this equation can be obtained  from the following Langevin equation
\beq
M\ddot {\cal R} =-\gamma \dot {\cal R} +\xi(t), \qquad \langle \xi_i(t)\xi_j(t')\rangle=\eta\, \delta_{ij}\delta(t-t').
\eeq
The relation $\eta=2\gamma T$ between the diffusion constant $\eta$ and the fiction coefficient $\gamma$ can be viewed as an Einstein equation and expresses the fact that both noise and friction have the same origin, as can be made obvious by rewriting Eq.~(\ref{eqforrhoQEDM4W}) as follows
\beq
{\cal L}=  -\v \cdot \nabla_{\cal R} +\frac{1}{2} \nabla_\p\cdot {\cal H}(0) \cdot \left(  \nabla_\p +\frac{\v}{T}\right).
\eeq

In the case of the abelian plasma, these approximations have been fully implemented and a complete description of ``quarkonium'' dynamics could be achieved, in the framework of the influence functional formalism (\cite{Blaizot:2015hya}). The semi-classical approximation yields naturally a Fokker-Planck equation which can be solved in terms of a Langevin equation. We obtain in fact two Langevin equations, one for the relative motion, and one for the center of mass motion. That for the relative motion is of the form
\beq\label{langevinrelative}
\frac{M}{2} \ddot \r^i=-\gamma_{ij} \v^j-\nabla^i V(\r) +\xi^i(\r,t),\quad \langle\xi^i(\r,t)\xi^i(\r,t')\rangle=\eta_{ij}(\r)\delta(t-t').
\eeq
where $\gamma_{ij}(\r)$ and $\eta_{ij}(\r)$ obey the Einstein relation 
$
\gamma_{ij}(\r)=\frac{1}{2T} \eta_{ij}(\r).
$
For an isotropic plasma, we have simply
\beq
\eta_{ij}(\r)=\delta_{ij}\eta(\r),\qquad \eta(\r)=\frac{1}{6}\left(\nabla^2 W(0)+\nabla^2 W(\r)  \right).
\eeq
Thus both the friction term and the noise term are expressed in terms of the imaginary potential, that is, all ingredients of the dynamics are calculated from the plasma correlation functions. 

\begin{figure}[h]
\begin{center}
\includegraphics[width=0.5\textwidth]{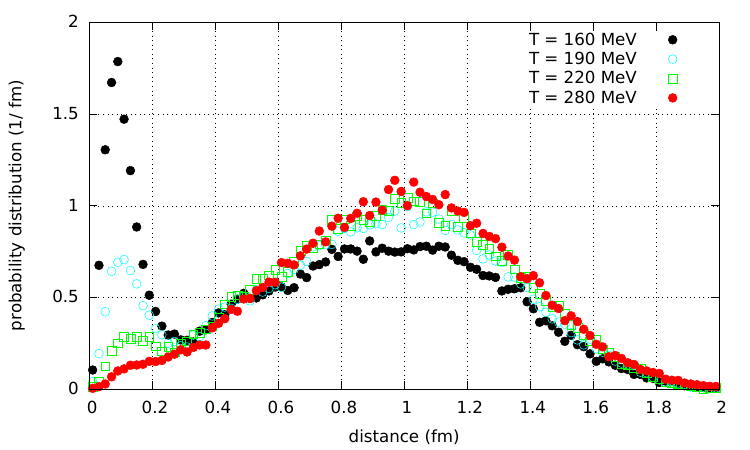}
\vspace{0cm}
\caption{This figure shows the distribution of distances to the nearest antiquark from a given quark. Simulations were performed for a system of 10 $Q\bar Q$ pairs in a cubic box of side 4 fm, with periodic boundary conditions. The peak at small distance reflects the presence of a bound state, which gradually disappears as the temperature increases. (From \cite{Blaizot:2015hya}.) }
\label{fig:simu}
\end{center}
\end{figure}

The Langevin equation associated with the center of mass motion is then
\beq\label{langevincm}
2M\ddot {\cal R}^i=-\gamma_{ij} \v^j+\xi^i(\r,t),
\eeq
where here $\v={\cal P}/(2M)$, with $\cal P$ the total momentum. Note that  while the Langevin equation for the relative motion does not depend on the center of mass, this is not so for the Langevin equation describing the center of mass motion, which depends on the relative coordinate: this is because, as we have already emphasized, the effect of the collisions on the system depends on its size, with small size dipoles being little affected by the typical plasma field fluctuations.

In this abelian context, the semi-classical dynanics is flexible enough to allow the treatment of many $Q\bar Q$ pairs, and follow in time the evolution of the bound states, their dissolution into free quarks, and the recombination of freely moving quarks into bound states.  In the final state, the populations of the various bound states as calculated by the Langevin simulations are found to be well accounted for by simple rate equations (see \cite{Blaizot:2015hya} for more details). 

An example of a simulation of the evolution of ten $c \bar c$ pairs in a box is given in Fig.~\ref{fig:simu}. This figure displays the distribution of the distances to the nearest antiquark from a given quark. In the absence of correlations this distribution is peaked at the average distance which in the present case is $\gtrsim1$ fm. The peak at short distance reflects the presence of bound states in the system, which gradually disappear as the temperature increases. 

As already emphasized earlier, the main obstacle to implement the semi-classical approximation in the QCD case is the exitence of singlet to octet transitions that change the sign of the interaction is a non-continuous way.

\section{Boltzmann equation in the quantum optical regime}
\label{sec:boltzmann_quarkonia}

A characteristic feature of the optical regime is that the quarkonium bound states provide the natural (or ``preferred'') basis to describe the dynamics. This regime may be handled in a number of ways. We shall here discuss the approach based on the  Boltzmann equation which can be derived from the master equation through a series of steps. We present here only the main results of \cite{Yao:2018nmy, Yao:2018sgn, Yao:2020xzw}.
\subsection{Boltzmann equation for a quarkonium}
We consider the regime where the temperature, or the Debye mass, is of the order of the binding energy. In this regime the dominant process leading to quarkonium dissociation is the absorption of thermal gluons, which can be handled by a Boltzmann equation with appropriate gain and loss terms.

In \cite{Yao:2018nmy}, a Lindblad master equation is formally derived for the reduced density matrix $\bra{\k_1,\psi_{n_1l_1s_1}}{\cal D}_Q(t)\ket{\k_2,\psi_{n_2l_2s_2}}$, where $\k$ denotes the center-of-mass momentum of the quarkonium and $nls$ labels the bound state (the radial excitation $n$, the orbital angular momentum $l$, and the spin $s$).
From this master equation, one can derive a Boltzmann equation for the phase-space distribution (obtained as a Wigner transform of the density matrix)
\begin{align}
    f_{nls}(\x, \k,t) \equiv \int\frac{d^3k'}{(2\pi)^3} e^{i\k'\cdot\x}
    \bra{\k + \frac{\k'}{2}, \psi_{nls}}
    {\cal D}_Q(t)\ket{\k-\frac{\k'}{2},\psi_{nls}},
\end{align}
where $f_{nls}(\x,\k,t)$ describes the center-of-mass phase-space distribution of color-singlet quarkonium in the bound state $nls$.
The resulting Boltzmann equation reads
\begin{align}
    \left(\frac{\partial}{\partial t} + \v\cdot \bm\nabla\right)f_{nls}(\x,\k,t)
    = {\cal C}^{(+)}_{nls}(\x,\k,t) - {\cal C}^{(-)}_{nls}(\x,\k,t),
\end{align}
where $\v = \frac{\k}{2M}$ is the center-of-mass velocity of the quarkonium.
The collision terms on the right-hand side describe the recombination and dissociation processes associated with the reaction $Q+\bar Q \leftrightarrow Q\bar Q+g$.
Here, $Q+\bar Q$ denotes a heavy quark-antiquark pair in a color-octet state $\ket{\p_{\rm cm},\Psi_{\p_{\rm rel}}, a}$, characterized by its center-of-mass momentum $\p_{\rm cm}$ and asymptotic relative momentum $\p_{\rm rel}$ in an octet channel $a$, while $Q\bar Q$ denotes a color-singlet bound state $\ket{\k,\psi_{nls}}$ with center-of-mass momentum $\k$ and quantum numbers $nls$.
Thermal gluons are in the Bose distribution $n_B(q)$.
The recombination and dissociation terms are given by
\begin{align}
    {\cal C}^{(+)}_{nls}(\x,\k,t)
    &= 
    \sum_a\int\frac{d^3p_{\rm cm}}{(2\pi)^3}
    \int\frac{d^3p_{\rm rel}}{(2\pi)^3}
    \int\frac{d^3q}{(2\pi)^3 2q}
    (1+n_B(q)) f_{Q\bar Q}(\x,\p_{\rm cm},\r=\bm 0,\p_{\rm rel},a,t)\nonumber \\
    &\qquad\times(2\pi)^4
    \delta^3(\k - \p_{\rm cm} - \q)
    \delta\left(-|E_{nls}|+q-\frac{\p_{\rm rel}^2}{M}\right)
    \frac{2T_F}{3N_c}q^2g^2
    |\bra{\psi_{nls}}\bm r\ket{\Psi_{\p_{\rm rel}}}|^2, \\
    {\cal C}^{(-)}_{nls}(\x,\k,t)
    &= \int\frac{d^3p_{\rm cm}}{(2\pi)^3}
    \int\frac{d^3p_{\rm rel}}{(2\pi)^3}
    \int\frac{d^3q}{(2\pi)^3 2q}
    n_B(q) f_{nls}(\x,\k,t)\nonumber \\
    &\qquad\times(2\pi)^4
    \delta^3(\k - \p_{\rm cm} - \q)
    \delta\left(-|E_{nls}|+q-\frac{\p_{\rm rel}^2}{M}\right)
    \frac{2C_F}{3}q^2g^2
    |\bra{\psi_{nls}}\bm r\ket{\Psi_{\p_{\rm rel}}}|^2,
\end{align}
where $E_{nls}<0$ is the energy of the bound states.
A few remarks are in order.
\begin{itemize}
\item The energy-conservation condition,
\begin{align}
    -|E_{nls}|+q+\frac{\k^2}{4M}
    = \frac{\p_{\rm rel}^2}{M}+\frac{\p_{\rm cm}^2}{4M},
\end{align}
is approximated as
\begin{align}
    -|E_{nls}|+q=\frac{\p_{\rm rel}^2}{M}.
\end{align}
This approximation amounts to neglecting the center-of-mass kinetic energies of the initial and final heavy-quark systems.
To justify it, consider a quarkonium state initially at rest in the medium.
After a few scatterings, its center-of-mass momentum becomes of order $T$, as does the center-of-mass momentum $\p_{\rm cm}$ of the heavy quark-antiquark pair.
Thus, $\k^2/4M\sim\p_{\rm cm}^2/4M\sim T^2/M\sim E^2/M$, whereas the virial theorem for a Coulombic bound state gives $\p_{\rm rel}^2/M\sim E$.
Since the quarkonium is nonrelativistic, $E\ll M$, and hence
\begin{align}
    \frac{\p_{\rm rel}^2}{M}
    \gg \frac{\k^2}{4M}\sim\frac{\p_{\rm cm}^2}{4M}.
\end{align}
This hierarchy justifies neglecting the center-of-mass kinetic energies in the energy-conservation condition.

\item In deriving the recombination term, one encounters the two-particle phase-space distribution $f_{Q\bar Q}(\x,\p_{\rm cm},\r,\p_{\rm rel},a,t)$ of the heavy quark-antiquark pair, where $\x$ and $\p_{\rm cm}$ are the center-of-mass coordinate and momentum, $\r$ and $\p_{\rm rel}$ are the relative coordinate and momentum, respectively, and $a$ labels a specific color-octet state.
Since the quarkonium bound-state size is of the order of the Bohr radius, the spatially nonlocal reaction can be approximated as local on the scale of the quarkonium, allowing us to set $\r=\bm 0$ in $f_{Q\bar Q}$.

\item Furthermore, under the molecular chaos assumption, correlations between the heavy quark and antiquark are neglected, and the two-particle distribution is approximated by the product of their single-particle phase-space distributions:
\begin{align}
    f_{Q\bar Q}(\x,\p_{\rm cm},\r=\bm 0,\p_{\rm rel},a,t)
    \approx \frac{1}{N_c^2} f_Q(\x,\p_1,t)f_{\bar Q}(\x,\p_2,t),
    \qquad\p_{\rm cm}=\p_1+\p_2, \qquad\p_{\rm rel}=\frac{\p_1-\p_2}{2}.
\end{align}
The factor $1/N_c^2$ accounts for the probability of finding the pair in a specific color configuration $a$ among the $N_c^2$ possible quark-antiquark color configurations.

\item The Boltzmann equation for quarkonium derived above can be extended to include higher-order processes in the multipole expansion in $gr$.
In \cite{Yao:2018sgn}, recombination and dissociation through inelastic scattering, $Q+\bar Q+g(q)\leftrightarrow Q\bar Q+g(q)$, are included.
These processes arise at order $g^2r$, one order of $g$ higher than the gluon absorption and emission processes, which occur at order $gr$.
Furthermore, elastic scattering, $Q\bar Q+g(q)\rightarrow Q\bar Q+g(q)$, is included as ${\cal C}_{nls}$, giving rise to momentum diffusion of the color-singlet quarkonium at order $g^2r^2$.
The resulting Boltzmann equation takes the schematic form
\begin{align}
    \left(\frac{\partial}{\partial t}+\v\cdot\bm\nabla\right)
    f_{nls}(\x,\k,t)
    = {\cal C}_{nls}^{(-)}-{\cal C}_{nls}^{(+)}
    +{\cal C}_{nls}.
\end{align}
\end{itemize}

\subsection{Coupled Boltzmann equations for quarkonia and heavy quark pairs}

For a complete description of quarkonium evolution in the medium, the Boltzmann equation for quarkonium must be coupled to transport equations for unbound heavy quarks.
In \cite{Yao:2020xzw}, the following coupled Boltzmann equations are solved for the quarkonium distribution $f_{nls}(\x,\k,t)$ and the distribution of unbound heavy quark-antiquark pairs $f_{Q\bar Q}(\x_Q,\p_Q,\x_{\bar Q},\p_{\bar Q},t)$:
\begin{align}
    \label{eq:coupled_Boltzmann_bound}
    \left(\frac{\partial}{\partial t}+\v\cdot\bm\nabla\right)f_{nls}(\x,\k,t)
    &= {\cal C}_{nls}^{(+)}-{\cal C}_{nls}^{(-)}, \\
    \label{eq:coupled_Boltzmann_unbound}
    \left(\frac{\partial}{\partial t} +\v_Q\cdot\bm\nabla_Q +\v_{\bar Q}\cdot\bm\nabla_{\bar Q}\right)
    f_{Q\bar Q}(\x_Q,\p_Q,\x_{\bar Q},\p_{\bar Q},t)
    &= {\cal C}_{Q\bar Q} - {\cal C}_{Q\bar Q}^{(+)} + {\cal C}_{Q\bar Q}^{(-)},
\end{align}
where $\v_Q=\p_Q/M$ and $\v_{\bar Q}=\p_{\bar Q}/M$.
The recombination and dissociation terms ${\cal C}^{(\pm)}$ include contributions from both the processes $Q+\bar Q\leftrightarrow Q\bar Q+g$ and $Q+\bar Q+g(q)\leftrightarrow Q\bar Q+g(q)$.
The collision term for unbound heavy quark-antiquark pairs is approximated as ${\cal C}_{Q\bar Q}={\cal C}_Q+{\cal C}_{\bar Q}$, based on the assumption that the interaction between $Q$ and $\bar Q$ is weak and vanishes upon averaging over random color configurations.
The collision term ${\cal C}_Q$ for a heavy quark accounts for elastic scattering, $Q+g(q)\leftrightarrow Q+g(q)$, and inelastic scattering, $Q+g(q)\leftrightarrow Q+g(q)+g$.
The collision term for the heavy antiquark is obtained analogously.
Importantly, the two-particle distribution retains information about correlations between the heavy quark and antiquark, even when their mutual interaction is neglected in the collision term.

\begin{figure}
\begin{center}
\includegraphics[width=0.49\textwidth]{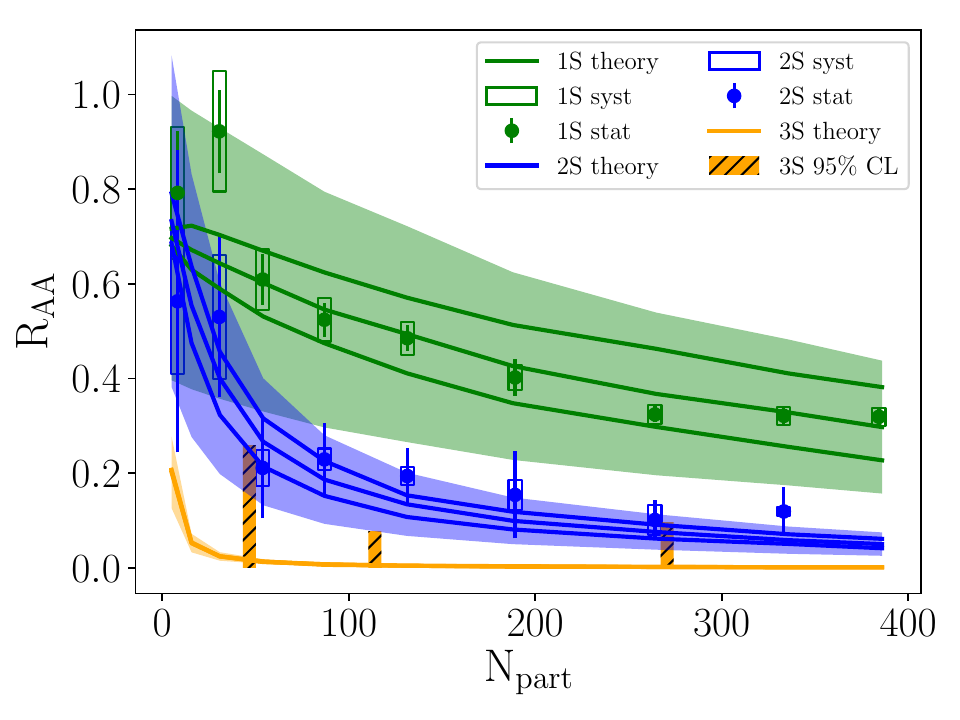}
\includegraphics[width=0.49\textwidth]{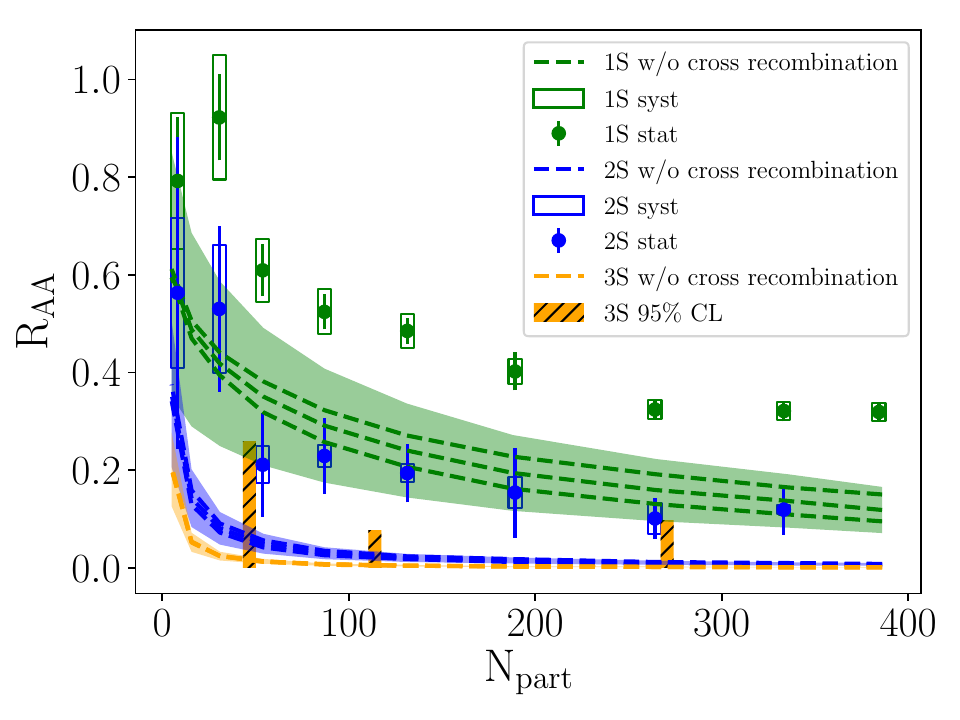}
\vspace{0cm}
\caption{Nuclear modification factor $R_{AA}$ for $\Upsilon(nS)$ as a function of centrality in PbPb collisions at $\sqrt{s_{NN}}=5.02$ TeV. 
The simulation results are compared with experimental data from the CMS Collaboration. 
The left and right panels show the results with and without cross-talk recombination, respectively. 
Reproduced from \cite{Yao:2020xzw}.}
\label{fig:coupled_Boltzmann}
\end{center}
\end{figure}

The authors implemented this framework in Monte Carlo simulations of the coupled Boltzmann equations and applied it to bottomonium production in heavy-ion collisions. 
Because only a small number of bottom-quark pairs are produced in a typical heavy-ion collision, uncorrelated recombination is much less effective for bottomonium than for charmonium, which is produced more abundantly.
Therefore, bottomonium production through recombination is dominated by correlated recombination.
The authors refer to the recombination process that allows the final bottomonium state to differ from the initially produced state as ``cross-talk'' recombination.
At leading order in the multipole expansion, cross-talk recombination occurs only through correlated recombination. 
To demonstrate the importance of this mechanism, they calculated the nuclear modification factor $R_{AA}$ for the $\Upsilon({\rm nS})$ states and compared the results with simulations in which cross-talk recombination was excluded (Fig.~\ref{fig:coupled_Boltzmann}).
The substantial difference between the two sets of simulation results highlights the potential importance of correlated recombination for bottomonium observables.

\section{Summary and outlook}
In this review, we have discussed the in-medium dynamics of heavy quarkonium from the perspective of open quantum systems, with particular emphasis on the quantum master equation approach. The interaction of a heavy quark-antiquark pair with the quark-gluon plasma (QGP) leads to dissipative quantum dynamics in which decoherence, color transitions, and energy exchange with the medium play essential roles. The open quantum system framework provides a natural description of these effects by treating the heavy quark-antiquark pair as the system and the QGP as its environment.

We have first introduced the general framework of open quantum systems and discussed the derivation of master equations for the reduced density matrix of heavy quarks. Under appropriate scale hierarchies, the resulting evolution equations can be cast into the Lindblad form, which guarantees the positivity and trace preservation of the density matrix (Section~\ref{sec:basics_oqs}). We have also discussed the relevant time scales and effective field theories that characterize quarkonium in a thermal medium, including the distinction between the quantum Brownian and quantum optical regimes. These considerations provide the basis for systematic descriptions of the interaction between quarkonium and the medium (Section~\ref{sec:regimes_quarkonia}).

A central feature of the master equation approach is its treatment of the color degrees of freedom. Transitions between color-singlet and color-octet configurations describe not only the dissociation of bound states but also their subsequent recombination. In particular, correlated recombination, in which the same heavy quark and antiquark that were initially produced together form a bound state again, is naturally incorporated into the quantum evolution. The master equation therefore provides a unified framework for describing both processes within a single evolution equation which conserves the probability (Section~\ref{sec:master_quarkonia}).

We have further discussed the relation between the master equation and descriptions based on complex and stochastic potentials. The imaginary part of the complex potential is closely related to the decoherence induced by interactions with the medium. However, non-Hermitian evolution alone does not preserve the probability of the heavy quark system and does not retain the information necessary to describe recombination. The Lindblad equation supplements this non-Hermitian evolution with quantum jump processes, thereby providing a more complete description of the dynamics (Section~\ref{sec:Nonhermitian_evolution}). We have also discussed how semiclassical approximations of the quantum evolution lead to kinetic descriptions, including Langevin and Boltzmann equations, and how these approaches can be used in phenomenological studies of quarkonium production in heavy-ion collisions (Section~\ref{sec:semi-classical} and \ref{sec:boltzmann_quarkonia}).

An important aspect of recent developments is the role of heavy-quark recoil in the master equation. Recoil corrections account for the energy difference between the heavy-quark states before and after a collision and are essential for describing the approach toward thermal equilibrium. Numerical studies have demonstrated that these corrections are important for reproducing the expected thermal distributions and can substantially affect the relaxation dynamics of bound states (Figs.~\ref{fig:steadystate_NRQCD} and \ref{fig:Gibbs_pNRQCD}). These findings highlight the importance of going beyond the static approximation for the medium when the characteristic energy scales of quarkonium are not negligible compared with the Debye screening mass.

Despite this progress, several important questions remain open. A more systematic understanding of the validity of the Markov and derivative expansions is needed, particularly when the binding energy becomes comparable to the Debye screening mass. The quantitative role of higher-order corrections, including recoil effects and the terms required to obtain the Lindblad form, also deserves further investigation.
Very recently, several authors have attempted to resum the expansion in $E/T$ to all orders, which may have significant implications for quarkonium dynamics at lower temperatures (\cite{BR:2025lhx, Hammou:2026yqh, Hammou:2026ecw, Brambilla:2026fxa}).
In addition, connecting the quantum master equation directly to realistic heavy-ion collision phenomenology requires further development of numerical methods capable of treating the spatial, momentum, and color degrees of freedom in realistic dimensions and evolving backgrounds.

Overall, the open quantum system approach offers a unified theoretical framework for understanding the nonequilibrium quantum dynamics of heavy quarkonium in the QGP. Further developments in its microscopic foundations, numerical implementation, and phenomenological applications will be essential for establishing a quantitative connection between quarkonium observables and the properties of hot QCD matter.

Beyond conventional quarkonium, extending the open quantum system framework to exotic quarkonium represents one of the most compelling frontiers of the field. The recent observation of the $X(3872)$ state in PbPb collisions by CMS (\cite{CMS:2021znk}) has triggered a lot of interest in the topic. The hope is that understanding the behavior of this exotic state in a QGP will shed light on its internal structure, a matter that is still under debate. For the $X(3872$), assumed to be a compact tetraquark within a Born--Oppenheimer description, Lindblad-based treatments have established both a potential approach to its thermal suppression and a coalescence model for Lindblad-driven recombination in Pb--Pb collisions at the LHC (\cite{Armesto:2024zad,Armesto:2025usb}); the results indicate that regeneration dominates the final yield and that the nuclear modification factor $R_\text{AA}$ may serve as a discriminating observable between compact tetraquark and hadronic molecule hypotheses. Extending this program to a rigorous first-principles level will require generalizing the NRQCD/pNRQCD-based derivations of the Lindblad equation to multiquark configurations, where the color-spin structure of the heavy-quark sector is richer and the
appropriate power-counting hierarchy has yet to be fully established. 

A related but complementary direction is the application of open quantum system concepts to cold atomic systems. Recent studies of heavy impurities immersed in ultracold atomic gases have demonstrated how medium-induced interactions and decoherence can be described within an open quantum system framework (\cite{sighinolfi2022stochastic, Akamatsu:2023yus}). Such systems provide experimentally accessible settings in which dissipative interactions and the interplay between impurity dynamics and medium fluctuations can be investigated in a controlled manner. The comparison between quarkonium in the QGP and impurity physics in cold atoms may therefore offer opportunities to identify universal aspects of open quantum dynamics across different many-body systems.

\begin{ack}[Acknowledgments]

While finishing in time to meet the deadline, we realize that more time and work would be needed to clarify many of the issues briefly covered in this review, even among ourselves! We hope nevertheless that this document will be found useful.
Y.A. acknowledges support from JSPS KAKENHI Grant Numbers JP23H01174 and JP23K25870. M.A.E. acknowledges support from the María de Maeztu Excellence Program under grant CEX2024-001451-M, from project PID2025-169343NB-C22 funded by MICIU/AEI/10.13039/501100011033, and from grants 2021-SGR-249 and 2025 SGR 00041 of the Generalitat de Catalunya.
\end{ack}

\begin{ack}[Declaration of Generative AI and AI-assisted technologies in the writing process]

During the preparation of this manuscript, the author used ChatGPT (OpenAI) to assist with English writing, including improving phrasing, clarity, and readability. The author reviewed and revised all AI-assisted suggestions and takes full responsibility for the final content of the manuscript.
\end{ack}

\bibliographystyle{Harvard}
\bibliography{reference}

\end{document}